\documentclass[aps,pra,reprint,superscriptaddress,nofootinbib]{revtex4-2}
\usepackage{amsmath,amssymb,bm,graphicx,booktabs}
\usepackage{float}
\usepackage[hidelinks]{hyperref}
\newcommand{\tr}{\operatorname{Tr}}
\newcommand{\id}{\mathbb I}
\newcommand{\D}{\mathcal D}
\newcommand{\R}{\mathcal R}
\newcommand{\ket}[1]{|#1\rangle}
\newcommand{\bra}[1]{\langle #1|}
\IfFileExists{appendices-labels.tex}{
\newlabel{app:countdetails}{{A}{1}{}{section*.2}{appendices.pdf}}
\newlabel{app:stability}{{A\,2}{1}{}{section*.4}{appendices.pdf}}
\newlabel{eq:sol}{{A5}{1}{}{equation.A.5}{appendices.pdf}}
\newlabel{app:retention}{{A\,3}{2}{}{section*.5}{appendices.pdf}}
\newlabel{app:indistinguishability}{{B\,1}{2}{}{section*.7}{appendices.pdf}}
\newlabel{eq:instr}{{B1}{2}{}{equation.B.1}{appendices.pdf}}
\newlabel{eq:instrprob}{{B2}{2}{}{equation.B.2}{appendices.pdf}}
\newlabel{app:ensemble}{{B\,2}{3}{}{section*.8}{appendices.pdf}}
\newlabel{eq:ensemble}{{B3}{3}{}{equation.B.3}{appendices.pdf}}
\newlabel{eq:finitechar}{{B4}{3}{}{equation.B.4}{appendices.pdf}}
\newlabel{app:energymoments}{{B\,3}{3}{}{section*.9}{appendices.pdf}}
\newlabel{eq:energymoment}{{B7}{3}{}{equation.B.7}{appendices.pdf}}
\newlabel{eq:energymomentcontrast}{{B8}{3}{}{equation.B.8}{appendices.pdf}}
\newlabel{eq:cumulantcontrast}{{B10}{4}{}{equation.B.10}{appendices.pdf}}
\newlabel{app:dim}{{C}{4}{}{section*.10}{appendices.pdf}}
\newlabel{tab:cost}{{S1}{5}{Maximum minimum pairwise contrast for three homogeneous statistical sectors measured using controlled-cycle interferometry, together with the corresponding inverse squared contrast}{table.1}{appendices.pdf}}
\newlabel{eq:gen}{{C4}{5}{}{equation.C.4}{appendices.pdf}}
\newlabel{app:robustness}{{D}{5}{}{section*.14}{appendices.pdf}}
\newlabel{app:commonprep}{{D\,1}{5}{}{section*.15}{appendices.pdf}}
\newlabel{eq:commonensemble}{{D1}{5}{}{equation.D.1}{appendices.pdf}}
\newlabel{fig:resources}{{S1}{6}{Resource requirements for detecting temporal order through particle exchange. (a) Minimum internal dimension required to distinguish $q$ statistical sectors whose cycle expectations first differ at order $k$. (b) Inverse squared measurement contrast for three statistical sectors at the minimum internal dimension (filled points), obtained using controlled-cycle interferometry. The open point corresponds to a twelve-color encoding with detection order three. The results correspond to homogeneous statistical sectors. Lines are guides to the eye}{figure.1}{appendices.pdf}}
\newlabel{eq:commoncycle}{{D3}{6}{}{equation.D.3}{appendices.pdf}}
\newlabel{app:preperrors}{{D\,2}{6}{}{section*.16}{appendices.pdf}}
\newlabel{eq:witness}{{D5}{6}{}{equation.D.5}{appendices.pdf}}
\newlabel{eq:robust}{{D7}{6}{}{equation.D.7}{appendices.pdf}}
\newlabel{app:circuit}{{E}{7}{}{section*.17}{appendices.pdf}}
\newlabel{app:encoding}{{E\,1}{7}{}{section*.18}{appendices.pdf}}
\newlabel{app:collisions}{{E\,2}{7}{}{section*.19}{appendices.pdf}}
\newlabel{fig:circuit}{{S2}{8}{Register implementation of the Floquet protocol and exchange measurements. (a) Conversion followed by collective relaxation and Hamiltonian evolution. The occupation registers are coherently uncomputed before the conditional conversion. (b) Interferometric measurement of the cyclic exchange $C_3=\mathcal R_{12}\mathcal R_{23}$, with the rightmost operator acting first. The projector $P_3$ can be measured using a three-level ancillary register. The circuits illustrate the logical operations independently of the hardware geometry}{figure.2}{appendices.pdf}}
\newlabel{app:readout}{{E\,3}{8}{}{section*.20}{appendices.pdf}}
\newlabel{app:thermo}{{F}{9}{}{section*.21}{appendices.pdf}}
\newlabel{eq:clusterweight}{{F4}{9}{}{equation.F.4}{appendices.pdf}}
\newlabel{app:trimer}{{F\,2}{9}{}{section*.23}{appendices.pdf}}
\newlabel{eq:dimerpartitionSM}{{F6}{9}{}{equation.F.6}{appendices.pdf}}
\newlabel{eq:trimerexpansion}{{F8}{9}{}{equation.F.8}{appendices.pdf}}
\newlabel{eq:trimerpartitionSM}{{F10}{9}{}{equation.F.10}{appendices.pdf}}
\newlabel{eq:trimerconfig}{{F11}{10}{}{equation.F.11}{appendices.pdf}}
\newlabel{eq:trimerweights}{{F13}{10}{}{equation.F.13}{appendices.pdf}}
\newlabel{eq:effectivepotts}{{F15}{10}{}{equation.F.15}{appendices.pdf}}
\newlabel{tab:effectivecouplings}{{S2}{10}{Effective dimensionless interactions between sector occupations at $K=3$. All four systems have $c_2=1/18$}{table.2}{appendices.pdf}}
\newlabel{app:thermalrelaxation}{{G}{10}{}{section*.25}{appendices.pdf}}
\newlabel{app:conditionalthermal}{{G\,1}{10}{}{section*.26}{appendices.pdf}}
\newlabel{eq:thermalresetSM}{{G3}{11}{}{equation.G.3}{appendices.pdf}}
\newlabel{eq:thermaljumps}{{G4}{11}{}{equation.G.4}{appendices.pdf}}
\newlabel{eq:gibbsdecomposition}{{G6}{11}{}{equation.G.6}{appendices.pdf}}
\newlabel{app:thermalMF}{{G\,2}{11}{}{section*.27}{appendices.pdf}}
\newlabel{eq:thermalMFSM}{{G9}{11}{}{equation.G.9}{appendices.pdf}}
\newlabel{eq:thermalZSM}{{G10}{11}{}{equation.G.10}{appendices.pdf}}
\newlabel{app:thermalpotential}{{G\,3}{11}{}{section*.28}{appendices.pdf}}
\newlabel{eq:thermalgradient}{{G13}{11}{}{equation.G.13}{appendices.pdf}}
\newlabel{eq:thermalgrowth}{{G16}{12}{}{equation.G.16}{appendices.pdf}}
\newlabel{eq:thermalgrowthtrimer}{{G17}{12}{}{equation.G.17}{appendices.pdf}}
\newlabel{eq:thermaldisorderedmultiplier}{{G18}{12}{}{equation.G.18}{appendices.pdf}}
\newlabel{eq:thermallinearboundary}{{G19}{12}{}{equation.G.19}{appendices.pdf}}
\newlabel{app:thermalstability}{{H}{12}{}{section*.29}{appendices.pdf}}
\newlabel{app:thermalorbit}{{H\,1}{12}{}{section*.30}{appendices.pdf}}
\newlabel{fig:thermalsupplement}{{S3}{13}{Robustness and finite-size properties of thermal temporal order. (a) Stability against conversion errors for different relaxation durations, at $K=3$ and $j=2.615$. (b) Stability against conversion errors for different exchange strengths, at $j=2.615$ and $\nu t_r=30$. The colored regions indicate whether temporal order is sustained from a fully polarized configuration by the generalized system only, by both the generalized and ordinary $m=6$ systems, or by neither system. The stars indicate the parameters used in Fig.~\ref {fig:thermalclock}. (c) Power spectra of the stroboscopic order parameter for the generalized and ordinary $m=6$ systems at $N=2400$. (d) Ensemble-averaged magnitude of the order parameter starting from uniformly populated sectors, for different system sizes. The parameters in (c) and (d) are those of Fig.~\ref {fig:thermalclock}}{figure.3}{appendices.pdf}}
\newlabel{app:thermalfluctuations}{{H\,2}{13}{}{section*.31}{appendices.pdf}}
\newlabel{app:thermalprobes}{{H\,3}{14}{}{section*.32}{appendices.pdf}}
\newlabel{eq:thermalPeqSM}{{H4}{14}{}{equation.H.4}{appendices.pdf}}
}{}
\begin{document}
\title{Encoded Parastatistical Time Crystals}
\author{Nakshatra Gangopadhay}
\affiliation{Department of Physics and Astronomy, Michigan State University, East Lansing, Michigan 48824 USA}
\date{November 30, 2026}
\begin{abstract}
Can exchange statistics control how temporal order is stabilized
and revealed?
Motivated by paraparticles, whose exchange statistics extend
beyond those of bosons and fermions, we construct dissipative
Floquet systems in which the dominant particle population cycles
through sectors with different encoded exchange rules.
We call the resulting phase an encoded parastatistical time crystal.
In our first model, we derive an exact mean-field phase boundary
independent of the exchange statistics.
For independently and uniformly populated internal states,
generalized exchange allows subharmonic oscillations to first
appear in an energy cumulant of arbitrarily high order,
independently of the time-crystalline period.
For instance, the mean and variance of the exchange energy can
remain stationary while its third cumulant oscillates, a signature
inaccessible to ordinary exchange in a uniform exchange chain
under the same conditions.
Within clusters too small to distinguish the sectors,
higher-order exchange generates effective multiparticle
interactions between sector occupations without lifting
their thermodynamic degeneracy.
Exploiting this mechanism, we construct a thermal Floquet
system with bistable mean-field dynamics, where generalized
exchange sustains period-tripled order while ordinary systems
with identical pair-exchange expectations relax to disorder
under the same driving, relaxation, and initial polarization.
Exchange statistics can thus determine not only the
physical signatures of temporal order, but also
whether it can be sustained.
\end{abstract}
\maketitle

\section{Introduction}

Periodic driving of quantum systems enables the realization of
phases of matter that have no equilibrium counterpart \cite{bukov,watanabe}. A striking
example is a discrete time crystal (DTC), wherein the discrete
time-translation symmetry of the drive is spontaneously broken,
leading to a robust subharmonic response in physical observables
\cite{wilczek,shapere,khemani,else2016,vonkeyserlingk,yao,elseprethermal,machadoprethermal,zhangdtc,choidtc,kyprianidis,randall,review}. Although period doubling is
the simplest realization of a DTC, higher-period time crystals
have been investigated in clock models and long-range interacting
systems \cite{surace,pizzin,pizzi,liurydberg,gossqutrit,maqudit,biswascentral,biswasspin,mishrachoudhury}. Furthermore, several studies have
demonstrated that dissipation can be harnessed to stabilize
temporal order in both quantum and classical systems
\cite{gong,mcginley,machado,gambetta,lazarides,oberreiter2019,yaoclassical,riera,oberreiter2021,kessler,yithomas,jara,anisur}.

The interplay between temporal order and unconventional
quasiparticles has been explored in the context of Majorana time
crystals and time-crystalline topological superconductors
\cite{bomantara,chew}. Another related development is Floquet
topological order, wherein periodic driving can permute
topologically distinct anyon types \cite{potter,po,will,willpara}.
Meanwhile, recent theoretical work has demonstrated that
particles obeying exchange statistics beyond those of bosons
and fermions can emerge as quasiparticle excitations in quantum
many-body systems \cite{wang}. Such paraparticles can exhibit
unconventional exclusion statistics and thermodynamic
properties, and their analog quantum simulation has recently
been investigated \cite{kimpara}. These developments raise a
natural question: how does the choice of particle exchange
statistics influence the manifestation and stabilization of
temporal order?

For ordinary bosons and fermions, exchanging two particles
interchanges their internal states, accompanied by a positive
or negative sign, respectively. Paraparticles allow for more
general transformations of the internal states under exchange,
while retaining the consistency requirements of particle
permutations \cite{green,messiah,ohnuki}. This additional freedom leads to an interesting
possibility: two exchange rules that are indistinguishable
through pair-exchange measurements may be distinguished through
exchanges involving a larger number of particles. Whether such
a distinction can be observed depends on both the exchange rules
and the preparation of the internal states.

We begin by constructing a simple dissipative Floquet model in
which particles carry a sector label in addition to their
internal degrees of freedom. Different exchange rules are
encoded through these labels rather than arising from intrinsic
quasiparticle statistics. The dominant particle population
cycles through the sectors, giving rise to a subharmonic
response. We refer to the resulting phase as an
\textit{encoded parastatistical time crystal}. The collective
dynamics admits an exact reduction to a scalar map in the
thermodynamic limit, allowing us to determine the phase boundary
analytically. In this model, the mechanism stabilizing temporal
order is independent of the exchange rules, allowing us to
isolate their role in determining its physical signatures.

We show that temporal order can manifest itself in higher
cumulants of the exchange energy even when its mean and lower
cumulants remain stationary. For independently and uniformly
populated internal states, the choice of exchange statistics
determines the lowest cumulant in which temporal order becomes
visible. This cumulant can be chosen arbitrarily high,
independently of the period of the time crystal. Ordinary
particle exchange restricts this hierarchy for uniform exchange
couplings along a chain, whereas generalized exchange statistics
allow us to overcome these restrictions.

This observation also has a thermodynamic consequence:
sectors with different exchange statistics can have identical
exchange free energies when the interactions are confined to
clusters smaller than the number of particles required to
distinguish their exchange rules. This provides a route to
incorporating exchange statistics into the stabilization of
temporal order without thermodynamically favoring any sector.

Motivated by this observation, we construct a second model
in which the relaxation dynamics depends on the thermal
properties of interacting clusters. Under the same driving
and relaxation protocol, and starting from the same polarized
configuration, we demonstrate that generalized exchange
statistics can sustain temporal order in a regime where
ordinary systems with equivalent pair-exchange properties
relax to disorder. For the same form of the Hamiltonian,
this distinction arises from effective multiparticle
interactions generated by the exchange statistics.
Finite-size simulations further show that the lifetime of
temporal order grows in a manner consistent with exponential
scaling with system size.

The two models thus play complementary roles: the simple clock
demonstrates how the choice of exchange statistics determines
the manifestation of temporal order, while the thermal clock
demonstrates how it can also influence its stabilization.

The remainder of this paper is organized as follows.
In Sec.~\ref{sec:model}, we introduce the generalized exchange
rules and construct the dissipative Floquet model.
In Sec.~\ref{sec:detect}, we investigate the manifestation of
temporal order in exchange measurements and energy fluctuations.
In Sec.~\ref{sec:ordinary}, we examine the restrictions imposed
by ordinary exchange statistics and the role of internal-state
preparation. In Sec.~\ref{sec:thermo}, we explore the
thermodynamic consequences of the exchange hierarchy, which we
subsequently use in Sec.~\ref{sec:thermal} to construct a
time crystal whose stabilization depends on exchange statistics.
Finally, in Sec.~\ref{sec:discussion}, we discuss our results
and possible directions for future work. Additional derivations
and technical details are provided in the Supplemental Material.

\section{Model and time-crystalline phase}
\label{sec:model}

\subsection{Encoded exchange statistics}

\begin{figure}[t]
\centering
\includegraphics[width=\columnwidth]{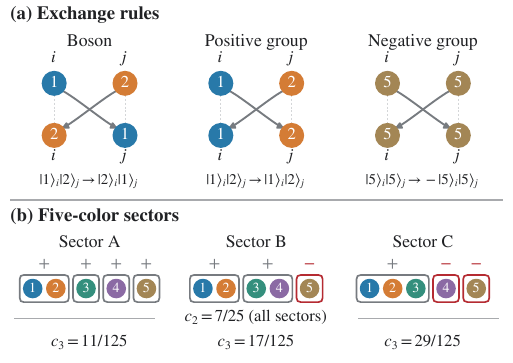}
\caption{Illustration of generalized particle exchange.
(a) Generalized exchange of two particles occupying spatial
modes $i$ and $j$, compared with ordinary bosonic exchange.
The gray paths represent spatial exchange, while the colored
circles denote the internal states. Exchange within a positive
(negative) group leaves the internal-state configuration
unchanged and introduces a positive (negative) sign.
(b) Three exchange sectors with five colors partitioned into
groups of different sizes and signs. For independently and
uniformly populated colors, the sectors have identical
pair-exchange expectations $c_2$ but distinct three-cycle
expectations $c_3$.}
\label{fig:exchange_rules}
\end{figure}

Consider two particles occupying spatial modes $i$ and $j$,
with internal states $a$ and $b$, respectively. We denote their
internal-state configuration by
$\ket{ab}\equiv\ket{a}_i\otimes\ket{b}_j$, with the ordering of
the spatial modes held fixed. For ordinary bosons and fermions,
particle exchange is described by $R=P$ and $R=-P$,
respectively, where $P\ket{ab}=\ket{ba}$ is the swap operator.
Paraparticles generalize this notion of particle statistics by
allowing spatial exchange to induce more general transformations
of the internal states \cite{wang}. For instance, exchanging
two paraparticles can leave their internal-state configuration
unchanged even when their internal states are different, as
illustrated in Fig.~\ref{fig:exchange_rules}(a).

In our model, each particle carries a sector label
$s=0,\ldots,q-1$ and an internal degree of freedom, which we
refer to as color. The local Hilbert space is
$\mathcal V=\bigoplus_s V_s$, where $V_s=\mathbb C^m$.
Within each sector, the $m$ colors are partitioned into
groups $G_\alpha$ of sizes $g_\alpha$, with
$\sum_\alpha g_\alpha=m$. We define the exchange rule
\begin{equation}
R_s\ket{ab}=\begin{cases}
\eta_\alpha\ket{ab},&a,b\in G_\alpha,\\
\xi_{\alpha\beta}\ket{ba},
&a\in G_\alpha,\ b\in G_\beta,\ \alpha\ne\beta,
\end{cases}
\label{eq:Rblock}
\end{equation}
where $\eta_\alpha=\pm1$ and
$\xi_{\alpha\beta}=\xi_{\beta\alpha}=\pm1$.
Exchange within a group leaves the color configuration
unchanged up to a sign, whereas exchange between different
groups interchanges the colors up to a sign. Ordinary bosonic
(fermionic) exchange is recovered by taking all groups to be
singletons with $\eta_\alpha=\xi_{\alpha\beta}=+1$ ($-1$).
Since the signs $\xi_{\alpha\beta}$ do not affect the
normalized traces of cyclic exchanges, we take
$\xi_{\alpha\beta}=+1$ unless otherwise stated.
These exchange rules realize the normal-form characters
classified in Ref.~\cite{lechner}. Their associated occupation
statistics are discussed in Sec.~\ref{app:dim} of the
Supplemental Material.

For particles belonging to different sectors, exchange acts
as $\R\ket{s,a;t,b}=\ket{t,b;s,a}$, while for $s=t$ it acts
according to $R_s$. The full exchange operator satisfies
\begin{equation}
\R^2=\id,\qquad
\R_{12}\R_{23}\R_{12}=\R_{23}\R_{12}\R_{23},
\end{equation}
ensuring consistency with particle permutations.
In our model, these exchange rules are encoded in quantum
registers rather than arising from intrinsic quasiparticle
statistics (see Sec.~\ref{app:encoding} of the Supplemental
Material).

To understand how different exchange rules can be
distinguished, we first consider independently and uniformly
populated colors, corresponding to an infinite internal
temperature. This preparation is independent of the choice
of color basis, with density matrix
$\rho_{\rm col}^{(k)}=\id/m^k$ for $k$ particles in a given
sector. The expectation value of a cyclic exchange
$C_k^{(s)}=R_{12}^{(s)}\cdots R_{k-1,k}^{(s)}$
is then given by its normalized trace. Only configurations
in which all $k$ colors belong to the same group contribute,
giving
\begin{equation}
t_{k,s}=\tr C_k^{(s)}
=\sum_\alpha\eta_\alpha^{k-1}g_\alpha^k,
\qquad
c_{k,s}=\frac{t_{k,s}}{m^k}.
\label{eq:char}
\end{equation}
The normalized character $c_{k,s}$ \cite{thoma,lechner}
has a simple physical interpretation: each group contributes
the probability $(g_\alpha/m)^k$ that all $k$ colors belong
to it, weighted by the sign $\eta_\alpha^{k-1}$. The signs
thus allow for cancellations in even-order exchanges but
play no role in odd-order exchanges.

By choosing the group sizes and signs, we can construct
sectors that are indistinguishable under lower-order exchanges
but distinguishable under higher-order exchanges.
Figure~\ref{fig:exchange_rules}(b) illustrates three such
sectors with identical pair-exchange expectations
$c_2=7/25$ but distinct three-cycle expectations.
Sectors that first become distinguishable under four-particle
exchange can be constructed in the same way, as we demonstrate
in the subsequent sections.

A collective cycle between the sectors in
Fig.~\ref{fig:exchange_rules}(b) would therefore produce a
subharmonic response in three-particle exchange while leaving
the pair-exchange expectation stationary.
We now construct a dissipative Floquet protocol that
stabilizes such a collective cycle independently of the
exchange rules.

\subsection{Dissipative Floquet protocol}

To stabilize a collective cycle between the sectors, we
periodically convert particles from one sector to the next
and introduce relaxation that favors the more populated
sectors, counteracting imperfections in the conversion.

We consider $N$ particles with sector occupation operators
$N_s=\sum_i\Pi_{i,s}$, where $\Pi_{i,s}$ projects onto sector
$s$ at site $i$. The Hamiltonian ($\hbar=1$) is given by
\begin{equation}
H_0=-\frac{J}{2N}\sum_s N_s^2
-g\sum_{i=1}^{N-1}\R_{i,i+1}.
\label{eq:H}
\end{equation}
The first term ($J>0$) favors the collective occupation of
a single sector, while the second describes nearest-neighbor
exchange. Since both terms conserve the sector occupations,
we introduce dissipative transitions between sectors to
restore polarization lost during imperfect conversion.
The dynamics is governed by the Lindbladian \cite{gorini,lindblad}
$\mathcal L_0\rho=-i[H_0,\rho]
+\sum_{i,s\ne t}\D[L_{i,t\to s}]\rho$,
where $\D[L]\rho=L\rho L^\dagger-\{L^\dagger L,\rho\}/2$
and
\begin{equation}
L_{i,t\to s}=\sqrt{\frac{\gamma}{N}}
(\ket{s}\bra{t}_i\otimes\id_m)
\sqrt{[N_s-N_t+1]_+}.
\label{eq:L}
\end{equation}
Here $[z]_+=\max(z,0)$ and $\gamma>0$.
Converting a particle from sector $t$ to sector $s$ changes
the alignment energy by $-J(n_s-n_t+1)/N$, where $n_s$
denotes the occupation of sector $s$ before the jump.
The transition rates are proportional to the positive
alignment energy released, preferentially transferring
particles from less populated to more populated sectors.
Although each jump converts a single particle, its rate
depends on the collective sector occupations.

Each driving period consists of an instantaneous cyclic
conversion followed by relaxation for a duration $t_r=T$.
Imperfect conversion is described by a local channel with
Kraus operators
\begin{equation}
K_{s,\ell}=\sqrt{p_\ell}\ket{s+\ell}\bra{s}\otimes\id_m,
\quad p_1=1-e,\quad p_{\ell\ne1}=\frac{e}{q-1},
\label{eq:kick}
\end{equation}
where sector labels are understood modulo $q$. A particle
is thus converted to the next sector with probability
$1-e$, while the remaining probability is distributed
uniformly among the other outcomes. The Floquet channel
is $\mathcal F=e^{t_r\mathcal L_0}\circ\mathcal K$, where
$\mathcal K$ is the product of the local conversion channels.

Neither the conversion nor the dissipative jumps act on
the colors. Since $H_0$ conserves all sector occupations
and the transition rates depend only on these occupations,
their distribution evolves independently of the exchange
rules for any initial state. Furthermore, the
permutation-symmetric, sector-diagonal ensemble with
uniformly populated colors is preserved by the Floquet
channel and commutes with $H_0$ (see
Sec.~\ref{app:ensemble} of the Supplemental Material).
The exchange term therefore plays no role in stabilizing
temporal order in this model, but determines the energy
statistics investigated below.

The collective cycle is characterized by the polarization
$Z=N^{-1}\sum_s\omega^s N_s$, where $\omega=e^{2\pi i/q}$.
For perfect conversion, an initially polarized state in
sector $s=0$ exhibits a response
$\langle Z(nT)\rangle=\omega^n$ with period $qT$.
In the absence of relaxation, imperfect conversion reduces
the rotating-frame polarization
$\omega^{-n}\langle Z(nT)\rangle$ by a factor
$r=1-qe/(q-1)$ per period in the regime $0<r<1$.
The stability of temporal order thus depends on whether
collective relaxation can compensate for this loss of
polarization.

\begin{figure*}[t]
\centering
\includegraphics[width=.8\textwidth]{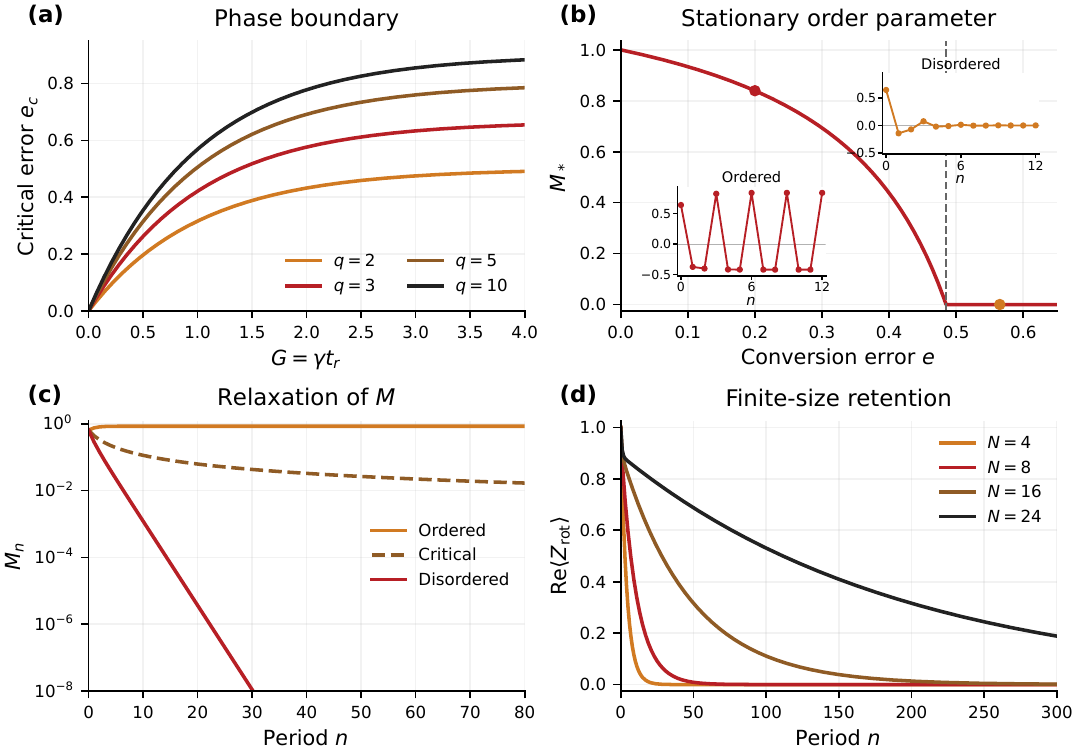}
\caption{Dissipative time-crystalline phase.
(a) Exact mean-field phase boundary for unbiased conversion
errors and different $q$, with temporal order below the
respective curves.
(b) Stationary order parameter for $q=3$ and $G=1.3$
($G=\gamma t_r$). Insets show the laboratory-frame
polarization $\mathrm{Re}\,Z(nT)$ for $e=0.2$ and
$e=e_c+0.08$, starting from $M_0=0.64$ with equal
minority populations.
(c) Critical and off-critical relaxation for the same
parameters and initial condition, with $e=0.2$, $e_c$,
and $e_c+0.08$.
(d) Exact finite-size rotating-frame polarization for
$q=3$, $e=0.25$, and $G=2$, starting fully polarized.
We consider the order-preserving conversion regime $r>0$.}
\label{fig:phase}
\end{figure*}

\subsection{Exact mean-field phase boundary}

Writing $\bm n=(n_0,\ldots,n_{q-1})$, the total transition
rate from sector $t$ to sector $s$ during relaxation is
\begin{equation}
W_{\bm n+\bm e_s-\bm e_t,\bm n}
=\frac{\gamma}{N}n_t[n_s-n_t+1]_+,
\label{eq:rate}
\end{equation}
where $\bm e_s$ is a unit vector. In the thermodynamic limit,
the sector populations $p_s=n_s/N$ obey \cite{kurtz}
\begin{equation}
\dot p_s=\gamma\sum_{t\ne s}
\min(p_s,p_t)(p_s-p_t),
\label{eq:mf}
\end{equation}
while conversion in the rotating frame sends
$p_s\mapsto rp_s+(1-r)/q$ (see
Sec.~\ref{app:countdetails} of the Supplemental Material).

While imperfect conversion tends to equalize the sector
populations, relaxation amplifies their imbalance. Both
processes preserve the population ordering in the rotating
frame for $r>0$. Consequently, the least occupied population
$b=\min_s p_s$ obeys a closed equation
$\dot b=\gamma b(qb-1)$, as follows from Eq.~\eqref{eq:mf}.
The population imbalance $M=1-qb$ therefore grows according
to $\dot M=\gamma M(1-M)$ during relaxation and is reduced
by a factor $r$ during conversion. Defining $G=\gamma t_r$,
we obtain the exact mean-field map
\begin{equation}
M_{n+1}=\frac{rM_n}{a+(1-a)rM_n},
\qquad a=e^{-G}.
\label{eq:map}
\end{equation}

A small population imbalance is amplified by a factor
$re^G$ over one driving period. Equation~\eqref{eq:map}
admits a nonzero stationary imbalance if and only if
$re^G>1$, yielding the critical conversion error
\begin{equation}
e_c(q)=\frac{q-1}{q}(1-e^{-G}).
\label{eq:ec}
\end{equation}
For $e<e_c$, any nonzero initial imbalance approaches
$M_*=(r-a)/[r(1-a)]$, whereas for $e\geq e_c$ the
populations approach the uniform state. If the initial
majority sector is unique, the minority populations become
equal at long times (see Sec.~\ref{app:stability} of the
Supplemental Material), giving the majority and minority
populations
\begin{equation}
x=\frac{1+(q-1)M_*}{q},\qquad
b=\frac{1-M_*}{q}.
\label{eq:xb}
\end{equation}
This distribution is stationary in the rotating frame
but cycles through the sectors in the laboratory frame,
producing a response with period $qT$ and polarization
amplitude $M_*$. The amplitude vanishes linearly as
$M_*\propto(e_c-e)$, with a mean-field critical exponent
of unity, while at the transition the relaxation becomes
algebraic, $M_n\propto n^{-1}$
[Fig.~\ref{fig:phase}(a)--(c)].

These results take the thermodynamic limit before the
long-time limit. For finite systems and $0<e<1$, the count
distribution eventually becomes sector symmetric.
Nevertheless, temporal order can persist for times
exponentially long in system size, as we prove for
sufficiently weak conversion errors and strong relaxation
(Sec.~\ref{app:retention} of the Supplemental Material).
Figure~\ref{fig:phase}(d) numerically illustrates the
increasing persistence of temporal order outside the
regime covered by this bound. In the ordered regime,
temporal coherence can be lost through phase slips between
symmetry-related polarized states, even when individual
realizations remain strongly polarized.

Having established temporal order independently of the
exchange rules, we now investigate how the choice of
exchange statistics determines its physical signatures.

\section{Exchange signatures of temporal order}
\label{sec:detect}

\subsection{From pair exchange to higher cycles}

While the temporal order established in
Sec.~\ref{sec:model} can be detected directly through the
sector populations, we now ask how it manifests itself in
measurements constructed solely from particle exchanges,
without directly probing the sector or color labels.

Consider first a collective cycle in which all particles
occupy the same sector at each stroboscopic time. For the
three sectors introduced in Fig.~\ref{fig:exchange_rules}(b),
pair exchange gives the same expectation value in every
sector, whereas cyclic exchange of three particles yields
different expectation values. To probe this distinction,
we consider the projectors
\begin{equation}
P_2=\frac{\id+R_{12}}{2},\qquad
P_3=\frac{\id+C_3+C_3^\dagger}{3},
\label{eq:read}
\end{equation}
where $C_3=R_{12}R_{23}$. These project onto states invariant
under pair exchange and cyclic three-particle exchange,
respectively. For independently and uniformly populated
colors, their expectation values are
$\langle P_2\rangle=(1+c_2)/2$ and
$\langle P_3\rangle=(1+2c_3)/3$.
While $\langle P_2\rangle=0.640$ in all three sectors,
$\langle P_3\rangle$ takes the values $0.392$, $0.424$,
and $0.488$ in sectors A, B, and C, respectively.
Thus, the period tripling manifests itself in three-particle
exchange but not in pair exchange.

More generally, if the cycle expectations of different
sectors coincide through order $k-1$ but differ at order
$k$, no measurement constructed solely from exchanges
among fewer than $k$ particles can distinguish these
sectors, provided the same measurement is performed in
every sector and the colors are independently and uniformly
populated (see Sec.~\ref{app:indistinguishability} of the
Supplemental Material). We denote this minimum detection
order by $k_*$ and refer to the absence of lower-order
exchange contrast as \textit{exchange masking}.
Since cyclic exchanges can be constructed from successive
pair exchanges, higher-order detection does not require
elementary multiparticle exchange interactions.

Does this distinction survive imperfect conversion?
Although particles are now distributed among different
sectors, the dynamics preserves independently and uniformly
populated colors within each sector configuration.
Since cyclic exchange permutes the sector labels, only
configurations in which all $k$ particles belong to the
same sector contribute to its expectation value.
In the thermodynamic limit, when sector $s$ is dominant,
we obtain
\begin{equation}
\langle C_k\rangle_s
=\sum_t p_t^kc_{k,t}
=b^k\sum_t c_{k,t}+(x^k-b^k)c_{k,s},
\label{eq:factor}
\end{equation}
where $C_k$ is now constructed from the full exchange
operators $\R$, and $x$ and $b$ are given by
Eq.~\eqref{eq:xb}. The temporal contrast, defined as the
difference between the largest and smallest expectation
values across the temporal phases, is therefore
\begin{equation}
\Delta C_k=(x^k-b^k)\Delta c_k,\hspace{0.3cm}
\Delta c_k=\max_s c_{k,s}-\min_s c_{k,s}.
\label{eq:contrast}
\end{equation}
The temporal contrast separates into a factor determined
by the collective dynamics and a factor determined by the
exchange statistics. Within the ordered phase, imperfect
conversion thus suppresses the magnitude of the exchange
response without changing its minimum detection order.

\onecolumngrid

\vspace{8pt}
\hrule height 0.2pt
\vspace{1pt}

\begin{figure}[H]
\centering
\includegraphics[width=.75\textwidth]{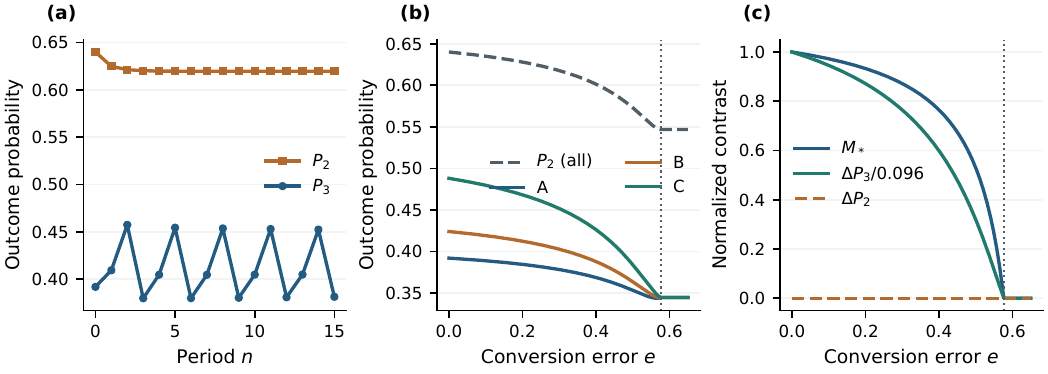}
\caption{Exchange signatures of period tripling for the
five-color family.
(a) Exact finite-size projector expectations for $N=24$,
$e=0.25$, and $G=2$, starting fully polarized in sector A.
The three-particle expectation exhibits a subharmonic
response, which gradually decays as temporal coherence is
lost. The pair-exchange expectation exhibits no subharmonic
contrast; after an initial relaxation toward the ordered
state, it remains insensitive to phase slips between
symmetry-related polarized states.
(b) Thermodynamic projector expectations in the three
temporal phases as a function of conversion error at $G=2$.
(c) Collective order parameter and normalized three-particle
contrast $\Delta P_3/0.096=x^3-b^3$.
The pair-exchange contrast remains zero.
Dotted vertical lines denote the critical conversion
error $e_c$.}
\label{fig:detect}
\end{figure}

\twocolumngrid

Figure~\ref{fig:detect} illustrates this behavior for the
five-color family. While imperfect conversion reduces the
three-particle contrast, the pair-exchange contrast remains
identically zero. Exchange masking also persists at finite
system sizes when comparing symmetry-related population
distributions (see Sec.~\ref{app:ensemble} of the
Supplemental Material). Near the transition,
$x^k-b^k=kM_*/q^{k-1}+O(M_*^2)$, so the exchange contrast
vanishes linearly with $e_c-e$, inheriting the critical
behavior of the collective order parameter.

Can this hierarchy of subharmonic responses also manifest
itself in the energy and its fluctuations, even when the
Hamiltonian contains only pairwise exchange interactions?

\subsection{Time-crystalline energy fluctuations}

To see how the hierarchy of exchange responses manifests
itself in the energy, consider the exchange Hamiltonian
of a three-particle cluster,
$H_{\rm ex}^{(3)}=-g(\R_{12}+\R_{23})$.
When $c_2$ is common to all sectors, the mean energy
$-2gc_2[x^2+(q-1)b^2]$ is independent of the temporal
phase. However, squaring the Hamiltonian gives
\begin{equation}
(H_{\rm ex}^{(3)})^2
=g^2(2\id+C_3+C_3^\dagger)
=g^2(\id+3P_3).
\end{equation}
Here $P_3$ is the cyclic-exchange projector defined in
Eq.~\eqref{eq:read}, constructed from the full exchange
operators $\R$. Successive exchanges on adjacent bonds
generate a cyclic exchange of three particles. Thus,
although the Hamiltonian contains only pairwise exchange
interactions, its second moment probes three-particle
exchange. For the five-color family, the contrast in
the energy variance is
\begin{equation}
\begin{split}
\Delta\operatorname{Var}(H_{\rm ex}^{(3)})
&=3g^2\Delta P_3\\
&=0.096g^2(M_*+M_*^2+M_*^3).
\end{split}
\label{eq:energycontrast}
\end{equation}
The mean exchange energy therefore remains stationary
while its fluctuations exhibit a period-$3T$ response.

This mechanism extends to higher energy cumulants.
Consider an open cluster of $N_c\geq k_*$ particles with
uniform nearest-neighbor exchange interactions,
$H_{\rm ex}^{(N_c)}=-g\sum_{i=1}^{N_c-1}\R_{i,i+1}$.
A cyclic exchange of $k$ particles requires at least
$k-1$ pair exchanges and therefore first contributes
to the $(k-1)$th moment of the energy. For independently
and uniformly populated colors on the thermodynamic
ordered orbit, when the cycle expectations first differ
at order $k_*$, the energy cumulants satisfy
\begin{align}
\delta\kappa_r&=0,\qquad r<k_*-1,\nonumber\\
\delta\kappa_{k_*-1}&=(-g)^{k_*-1}(N_c-k_*+1)\nonumber\\
&\quad\times(k_*-1)!\,\delta\langle C_{k_*}\rangle,
\label{eq:maincumulant}
\end{align}
where $\delta$ denotes the difference between temporal
phases and $g\ne0$. The derivation and its extension to
the full Hamiltonian $H_0$ are presented in
Sec.~\ref{app:energymoments} of the Supplemental Material.

The first responding energy cumulant thus lies one order
below the minimum detection order. To illustrate this
beyond the energy variance, we construct three sectors
with eighteen colors each, whose signed group sizes are
\begin{align}
A&=(7,-5,-1,-1,-1,-1,-1,-1),\nonumber\\
B&=(7,-4,-4,1,1,-1),\nonumber\\
C&=(-6,5,5,2),
\end{align}
where the sign of each entry denotes the exchange sign
within the corresponding group. Using Eq.~\eqref{eq:char},
we obtain identical pair- and three-cycle expectations,
\begin{equation}
c_2=\frac{1}{18},\qquad c_3=\frac{79}{972},
\end{equation}
while the four-cycle expectations differ,
\begin{equation}
(c_{4,A},c_{4,B},c_{4,C})
=\frac{1}{18^4}(1770,1890,-30).
\end{equation}
Although the minimum internal dimension for three such
sectors is eleven (Sec.~\ref{app:dim} of the Supplemental
Material), we use the eighteen-color family because its
pair character coincides with that of ordinary
eighteen-color bosons, allowing a direct comparison with
ordinary exchange in Sec.~\ref{sec:thermal}.
Consequently, by Eq.~\eqref{eq:maincumulant}, both the
mean and variance of the exchange energy remain stationary,
while its third cumulant exhibits a subharmonic response.

By choosing the exchange rules, we can therefore control
which energy cumulant first exhibits temporal order
without introducing higher-body interactions into the
Hamiltonian. Note that the energy distribution of the
cluster cannot be obtained by separately measuring its
noncommuting bond energies. An interferometric procedure
for probing the cluster energy distribution is discussed
in Sec.~\ref{app:readout} of the Supplemental Material.

\section{Beyond ordinary exchange statistics}
\label{sec:ordinary}

\subsection{Control of the responding energy cumulant}
\label{sec:optimal}

\begin{figure*}[t]
\centering
\includegraphics[width=.8\textwidth]{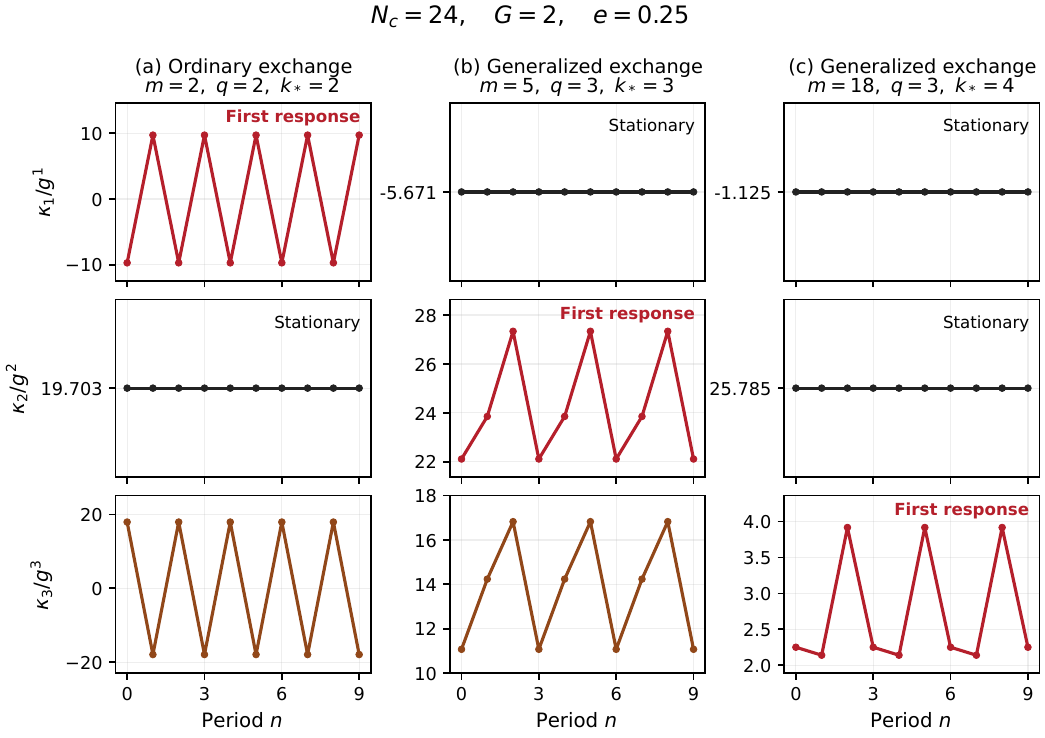}
\caption{Control of the responding energy cumulant through
particle exchange. Exchange-energy cumulants $\kappa_r$
of an open cluster of $N_c=24$ particles with
$H_{\rm ex}^{(N_c)}=-g\sum_i\mathcal R_{i,i+1}$,
on the ordered orbit of the dissipative Floquet protocol
($G=2$, $e=0.25$) with independently and uniformly
populated colors. Red denotes the first responding
cumulant, black denotes stationary cumulants, and brown
denotes higher cumulants.
(a) Ordinary boson--fermion cycle
($m=2$, $q=2$, $k_*=2$): the mean energy responds first,
with stationary even cumulants and alternating odd
cumulants.
(b) Generalized exchange ($m=5$, $q=3$, $k_*=3$):
temporal order first appears in the variance.
(c) Generalized exchange ($m=18$, $q=3$, $k_*=4$):
temporal order first appears in the third cumulant.
The cumulants are computed from moments of the cluster
Hamiltonian rather than from separate bond measurements.}
\label{fig:cumulants}
\end{figure*}

The five- and eighteen-color families demonstrate that
the first responding energy cumulant can be changed
without altering the period of temporal order
[Fig.~\ref{fig:cumulants}(b) and (c)].
This freedom extends to arbitrarily high orders.
By suitably choosing the group sizes, we can construct
$q$ statistical sectors whose cycle expectations coincide
through order $k-1$ but take $q$ distinct values at order
$k$. The construction of these sectors, together with
the internal dimensions and measurement resources
required to distinguish them, is discussed in
Sec.~\ref{app:dim} of the Supplemental Material.
The period of temporal order and its minimum detection
order can therefore be chosen independently, although
accessing higher-order responses can require substantially
larger internal dimensions and measurement resources.

In contrast, ordinary particle exchange places a strong
restriction on this hierarchy. Consider $m=n_B+n_F$
colors, of which $n_B$ obey bosonic and $n_F$ obey
fermionic exchange rules. Exchange interchanges the colors
and introduces a minus sign only when both colors are
fermionic. For independently and uniformly populated
colors, we obtain
\begin{equation}
\begin{aligned}
c_k^{\rm ord}
&=\frac{n_B+(-1)^{k-1}n_F}{m^k},\\
c_3^{\rm ord}
&=\frac{1}{m^2},\qquad
c_{k+2}^{\rm ord}=c_3^{\rm ord}c_k^{\rm ord}.
\end{aligned}
\label{eq:ordinary}
\end{equation}
Unlike generalized exchange, ordinary exchange is
characterized here by only two quantities: the internal
dimension and the bosonic--fermionic imbalance.
Equation~\eqref{eq:ordinary} gives
\begin{equation}
c_{2r+1}^{\rm ord}=\frac{1}{m^{2r}},
\qquad
c_{2r}^{\rm ord}=\frac{c_2}{m^{2r-2}},
\qquad r\geq 1.
\label{eq:ordinaryhigher}
\end{equation}
Consequently, agreement under pair and three-particle
exchange implies agreement at all higher orders.

By Eq.~\eqref{eq:maincumulant}, differences between
ordinary exchange sectors must therefore first manifest
themselves in the mean or variance of the exchange energy.
For sectors with the same internal dimension, only the
mean can respond first [Fig.~\ref{fig:cumulants}(a)].
These restrictions apply to sufficiently large open
clusters with uniform nearest-neighbor exchange couplings
and independently and uniformly populated colors, and
extend to representations with ordinary exchange
characters \cite{lechner,foundation}. The comparison
between unequal internal dimensions concerns separately
occupied sectors rather than our equal-dimensional
Floquet protocol.

Fixing a nonzero pair character therefore restricts
ordinary exchange to a finite set of internal dimensions
and hence of higher-cycle expectations.
This restriction will become important when we compare
the thermodynamic properties of ordinary and generalized
exchange in Secs.~\ref{sec:thermo} and \ref{sec:thermal}.

The distinction is particularly evident in
Fig.~\ref{fig:cumulants}(c).
Under the conditions considered here, ordinary exchange
cannot give rise to a subharmonically oscillating third
energy cumulant while both the mean and variance remain
stationary.
The hierarchy of energy fluctuations thus provides a
physical signature of generalized exchange inaccessible
to ordinary statistics under the same conditions.

\subsection{Statistics versus internal preparation}

So far, we have considered independently and uniformly
populated colors. However, exchange measurements depend
on both the exchange rules and the internal states of
the particles. For ordinary exchange with independent
color probabilities $w_i$ and exchange signs $\eta_i$,
the cycle expectation is
$c_k^{\rm ord}=\sum_i\eta_i^{k-1}w_i^k$.
Comparing this expression with Eq.~\eqref{eq:char},
we see that a group of $g_i$ uniformly populated
colors behaves, under cyclic exchange, like a single
ordinary color occupied with probability $w_i=g_i/m$.
Thus, by choosing different internal preparations
in different sectors, ordinary exchange can reproduce
the hierarchy of cycle expectations associated with
generalized exchange \cite{thoma,lechner,vershik}.
In particular, reproducing sector-dependent odd-cycle
expectations in this way requires different color
populations in different sectors, whereas the comparison
above uses the same preparation for all sectors.

Can we distinguish the effects of exchange statistics
without requiring uniformly populated colors?
Consider particles independently prepared in the same
state $\rho_c$ in every sector, diagonal in the color
basis that defines the bosonic and fermionic colors.
For the ordinary exchange rule defined in
Sec.~\ref{sec:optimal}, this preparation is preserved
by the Floquet dynamics. Since a cyclic exchange
contributes to the expectation value only when all
participating particles have the same color, and an
odd cycle involves an even number of pair exchanges,
the exchange signs multiply to unity.
On the thermodynamic ordered orbit, we therefore obtain
\begin{equation}
\langle C_{2j+1}\rangle_s^{\rm ord}
=\tr\rho_c^{2j+1}
[x^{2j+1}+(q-1)b^{2j+1}],
\qquad j\geq1.
\label{eq:odd}
\end{equation}
The odd-cycle expectations are thus independent of
the temporal phase, even for nonuniform color
populations. For generalized exchange, however,
different groupings of colors can give rise to
different odd-cycle expectations under the same
preparation.

Unlike the uniform-preparation result, this distinction
depends on the exchange representation relative to
the prepared state. Moreover, correlations between
particles or sector-dependent preparations can
produce odd-cycle contrast even for ordinary exchange \cite{tichy,shchesnovich,menssen,brod,pont},
while nonuniform populations can lift the lower-order
masking of generalized exchange.

The uniform reference preparation can be restored
at readout by independently randomizing the internal
states of each particle while preserving its sector
label. For temporal phases related by sector relabeling,
the exchange masking hierarchy can thus be recovered
even when the preceding dynamics generates nonuniform
or correlated internal states, as will be the case
for the thermal clock in Sec.~\ref{sec:thermal}.
Further details concerning the representation dependence
and sensitivity to preparation errors are discussed in
Secs.~\ref{app:commonprep} and \ref{app:preperrors}
of the Supplemental Material.

So far, generalized exchange has allowed us to realize
physical signatures of temporal order inaccessible to
ordinary exchange under the same conditions, while the
mechanism stabilizing temporal order remains independent
of the exchange rules. Can generalized exchange also
sustain temporal order in a regime where ordinary
exchange cannot?

\section{Thermodynamic consequences of exchange masking}
\label{sec:thermo}

So far, we have exploited exchange masking to control
how temporal order manifests itself in physical observables.
Interestingly, the same property has a thermodynamic
consequence: exchange statistics can influence the
thermodynamics of an interacting system without favoring
any particular statistical sector.
This provides a route to incorporating exchange statistics
into the stabilization of temporal order itself.

Consider a cluster of $\ell$ particles interacting
through the exchange Hamiltonian
\begin{equation}
H_{\rm ex}^{(\ell)}
=-\sum_{i<j}^{\ell}g_{ij}\R_{ij},
\label{eq:clusterH}
\end{equation}
where $g_{ij}$ denotes the exchange coupling between
particles $i$ and $j$, and $\R_{ij}$ represents the
transposition $(ij)$.
As discussed in Sec.~\ref{sec:detect}, successive
pair exchanges generate cyclic exchanges involving
larger numbers of particles. However, within a cluster
of $\ell$ particles, no exchange process can generate
a cycle involving more than $\ell$ particles.

Consequently, if $\ell<k_*$, all moments of the
exchange Hamiltonian, evaluated with uniformly
populated internal states, are identical for clusters
occupied entirely by particles from any one sector.
This follows because each moment involves products
of exchange operators whose normalized traces
factorize into cycle expectations of order at most
$\ell$.
For sectors with the same internal dimension, this
implies identical exchange-energy spectra, including
their degeneracies, and hence identical partition
functions,
\begin{equation}
\mathcal Z_{\ell,s}(\beta)
=\mathcal Z_{\ell,t}(\beta),
\qquad \ell<k_*,
\label{eq:thermalequivalence}
\end{equation}
where $\mathcal Z_{\ell,s}(\beta)$ is the partition
function of a cluster occupied entirely by particles
from sector $s$, and $\beta$ is the inverse temperature.
This equivalence holds at all temperatures and for
arbitrary exchange couplings within the cluster.
For $\ell\geq k_*$, exchange processes capable of
distinguishing the sectors can contribute to the
partition function.

The same argument applies to clusters containing
particles from different sectors. For $\ell<k_*$,
the statistical weight of a cluster remains unchanged
under relabeling of its sectors. Exchange interactions
can therefore favor configurations in which particles
occupy the same sector without favoring any particular
sector.

Does this equivalence still leave room for
thermodynamic effects of exchange statistics that
ordinary exchange cannot reproduce?
For a cluster of two particles, the normalized
partition function depends only on the pair character
$c_2$ and is therefore identical for ordinary and
generalized exchange with the same pair character.
For larger clusters, however, higher-order exchange
processes contribute to the partition function even
when the Hamiltonian contains only pairwise interactions.

This suggests a general construction in which particles
interact within clusters of size
\begin{equation}
3\leq\ell<k_*.
\label{eq:clustercondition}
\end{equation}
The lower bound allows exchange processes beyond pair
exchange to influence the thermodynamics, while the
upper bound ensures thermodynamic equivalence between
the statistical sectors.

As a concrete realization, consider the eighteen-color
family introduced in Sec.~\ref{sec:detect}, for which
$k_*=4$. We divide the particles into trimers with
exchange Hamiltonian
$H_{\rm ex}^{(3)}=-g(\R_{12}+\R_{23})$.
Since the three sectors have identical pair and
three-cycle expectations, their trimer thermodynamics
are identical. However, the three-cycle expectation
contains information about the exchange statistics
that is absent from pair exchange.

This distinction can be seen directly from the
normalized partition function of a trimer occupied
entirely by particles from one sector,
\begin{align}
z_3(K)
&=a_0+c_2\sinh(2K)\nonumber\\
&\quad+\frac{2c_3}{3}
[\cosh(2K)-\cosh K],
\label{eq:trimerpartition}
\end{align}
where $K=\beta g$ and
$a_0=[\cosh(2K)+2\cosh K]/3$.
The three terms represent the statistics-independent
contribution, the contribution from pair exchange,
and that from three-particle exchange, respectively.

For the eighteen-color family, all three sectors have
$c_2=1/18$ and $c_3=79/972$.
To isolate the effects of three-particle exchange,
we compare this family with ordinary systems having
the same pair character.
From Eq.~\eqref{eq:ordinary}, this requires
$n_B-n_F=m^2/18$.
The requirement that $n_B$ and $n_F$ be nonnegative
integers restricts the possible ordinary systems to
those with six, twelve and eighteen colors, with
$(n_B,n_F)=(4,2)$, $(10,2)$ and $(18,0)$, respectively.
As in Sec.~\ref{sec:ordinary}, the exchange characters
are defined with uniformly weighted internal states.

Although these ordinary systems reproduce the pair
character of the generalized family, their three-cycle
expectations are fixed by their internal dimensions,
$c_3^{\rm ord}=1/m^2$.
In contrast, the additional freedom in choosing the
group sizes allows the eighteen-color family to realize
a larger three-cycle expectation than any of the
pair-matched ordinary systems.

\begin{figure}[t]
\centering
\includegraphics[width=\columnwidth]
{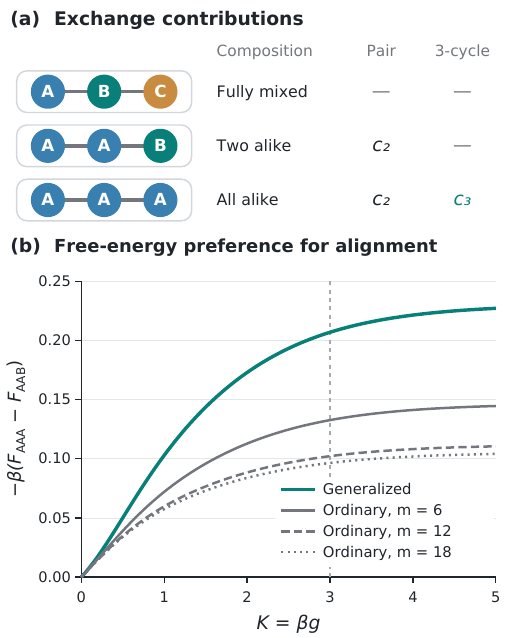}
\caption{
Thermodynamic consequences of generalized exchange
in interacting trimers.
(a) Contributions of pair and three-particle exchange
to the statistical weights of different sector
configurations. The three-cycle contribution survives
only when all three particles occupy the same sector.
(b) Dimensionless free-energy difference
$-\beta(F_{AAA}-F_{AAB})$ between homogeneous trimers
and trimers with two particles occupying the same
sector, with the statistical weight of the latter
averaged over the three possible arrangements.
Since the pair character is identical in all four
systems, the differences between the curves arise
entirely from three-particle exchange.
The vertical dashed line indicates $K=3$, used in
the following section.
}
\label{fig:trimerthermo}
\end{figure}

To understand how this difference affects the sector
occupations, consider the possible configurations
of a trimer, illustrated in Fig.~\ref{fig:trimerthermo}(a).
Its particles may all occupy the same sector,
two may occupy one sector and the third another,
or all three may occupy different sectors.
For the latter two configurations, a three-particle
cyclic exchange changes the sector configuration
and therefore does not contribute to its statistical
weight. These configurations consequently have
identical normalized statistical weights for generalized
exchange and the pair-matched ordinary systems.

The difference arises only when all three particles
occupy the same sector. As seen from
Eq.~\eqref{eq:trimerpartition}, increasing the
three-cycle expectation increases the statistical
weight of these configurations.
Figure~\ref{fig:trimerthermo}(b) shows the resulting
free-energy preference for homogeneous trimers
as a function of $K$. Generalized exchange exhibits
a stronger preference for homogeneous sector
occupations than any of the pair-matched ordinary
systems. 

Thus, although the microscopic Hamiltonian contains
only pairwise exchange interactions, generalized
exchange enhances the effective three-body interaction
between sector occupations. Since this enhancement
is identical for all three sectors, it favors
sector polarization without explicitly breaking
the symmetry between them.

These results describe the equilibrium properties
of isolated clusters. In the following section,
we incorporate these properties into the thermal
relaxation of a periodically driven system, allowing
the exchange statistics itself to influence the
stability of temporal order.

\section{Statistics-dependent stabilization of temporal order}
\label{sec:thermal}

In our first model, the exchange statistics determined
the physical signatures of temporal order but played
no role in its stabilization. Having established that
generalized exchange can enhance the thermodynamic
preference for particles to occupy the same sector,
we now investigate whether this property can be
exploited to stabilize temporal order itself.

\subsection{Thermal Floquet protocol}

We divide the $N$ particles into $N/3$ trimers,
retaining the collective interaction introduced in
Sec.~\ref{sec:model}. The Hamiltonian during the
relaxation stage is
\begin{equation}
H_{\rm th}
=-\frac{J}{2N}\sum_s N_s^2
-g\sum_{a=1}^{N/3}
\left(
\R_{3a-2,3a-1}+\R_{3a-1,3a}
\right).
\label{eq:thermalH}
\end{equation}
The collective interaction favors macroscopic sector
polarization, while the exchange interactions within
each trimer provide an additional preference for
particles to occupy the same sector, as discussed
in Sec.~\ref{sec:thermo}.

Since the Hamiltonian conserves the sector occupations,
it cannot by itself restore the polarization lost during
imperfect conversion.
Moreover, the dissipative transition rates in our first
model depend only on the sector occupations and are
therefore insensitive to the exchange energies.
To allow exchange statistics to influence the restoration
of polarization, we replace this dissipative mechanism
with a thermal relaxation process that accounts for
the relative free energies of different trimer
configurations.

\begin{figure*}[t]
\centering
\includegraphics[width=0.8\textwidth]
{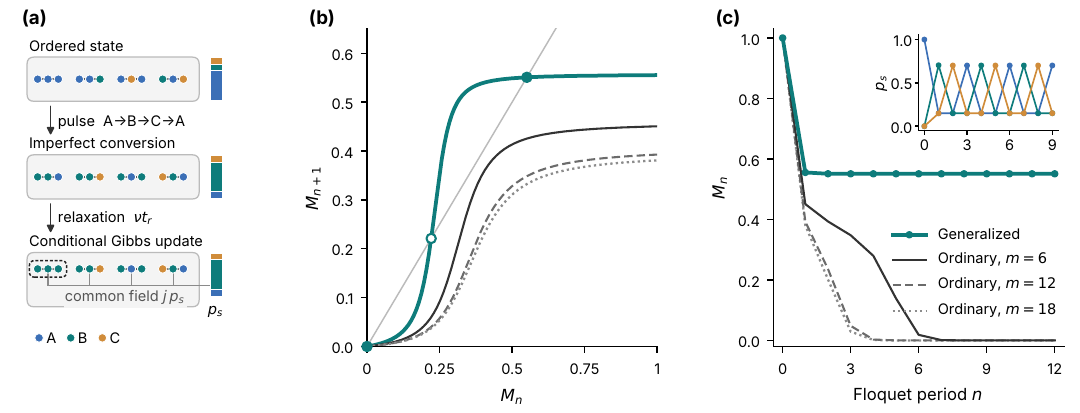}
\caption{
Statistics-dependent stabilization of temporal order.
(a) Schematic of the thermal Floquet protocol.
An imperfect conversion pulse is followed by
conditional Gibbs updates of individual trimers,
with the collective interaction coupling their
sector occupations.
(b) One-period polarization map in the rotating
frame for the eighteen-color generalized family
and the three pair-matched ordinary systems.
Filled and open circles denote stable and unstable
fixed points, respectively, of the generalized map.
The gray line denotes $M_{n+1}=M_n$.
(c) Polarization trajectories starting from the
same fully polarized configuration, $M_0=1$.
The inset shows the sector populations of the
generalized system in the laboratory frame.
The parameters are $K=3$, $j=2.615$,
$\nu t_r=30$, and $e=0.025$.
}
\label{fig:thermalclock}
\end{figure*}

As illustrated in Fig.~\ref{fig:thermalclock}(a),
each trimer is updated at a rate $\nu$ to its
conditional Gibbs state, taking into account the
sector occupations of the remaining particles.
For a trimer $\mathcal C$, this state is
\begin{equation}
\rho_{\mathcal C}^{\rm th}(\bm n)
=
\frac{e^{-\beta H_{\mathcal C}(\bm n)}}
{\tr_{\mathcal C}e^{-\beta H_{\mathcal C}(\bm n)}},
\label{eq:conditionalGibbs}
\end{equation}
where the conditional Hamiltonian is
\begin{equation}
H_{\mathcal C}(\bm n)
=H_{\rm ex}^{(3)}
-\frac{J}{2N}\sum_s
(n_s+N_{\mathcal C,s})^2.
\label{eq:conditionalH}
\end{equation}
Here, $n_s$ and $N_{\mathcal C,s}$ denote the
occupations of sector $s$ outside and within
the trimer, respectively.

Denoting the conditional thermal update by
$\mathcal T_{\mathcal C}$, the relaxation generator
takes the form
\begin{equation}
\mathcal L_{\rm th}\rho
=-i[H_{\rm th},\rho]
+\nu\sum_{\mathcal C}
\left(\mathcal T_{\mathcal C}\rho-\rho\right).
\label{eq:thermalL}
\end{equation}
This constitutes an engineered thermal reservoir
with collective feedback. In the absence of driving,
the conditional updates satisfy detailed balance
with respect to the Gibbs state of $H_{\rm th}$ \cite{kastoryano,chensampler}.
The construction of the corresponding dissipative
operators is discussed in Sec.~\ref{app:conditionalthermal}
of the Supplemental Material.

We retain the periodic conversion of
Eq.~\eqref{eq:kick}, followed by thermal relaxation
for a duration $t_r$.
As in our first model, imperfect conversion reduces
the sector polarization, while relaxation tends to
restore it. However, the extent to which polarization
is restored now depends on the relative free energies
of the different trimer configurations, and hence
on their exchange statistics.

\subsection{Statistics-dependent temporal order}

In the thermodynamic limit, the collective interaction
acts on each trimer as an effective field determined
by the macroscopic sector populations $p_s$.
The conditional Hamiltonian then reduces to
\begin{equation}
h_{\rm th}(\bm p)
=H_{\rm ex}^{(3)}
-J\sum_s p_s N_{\mathcal C,s}.
\label{eq:thermalMFH}
\end{equation}
Each thermal update replaces the occupations of
a trimer with those sampled from its conditional
Gibbs state. Consequently, the macroscopic sector
populations evolve according to
\begin{equation}
\dot p_s
=\nu\left[P_s^{\rm eq}(\bm p)-p_s\right],
\label{eq:thermalMF}
\end{equation}
where $P_s^{\rm eq}(\bm p)$ is the equilibrium
fraction of particles occupying sector $s$ within
a trimer subject to the effective field.

Thermal relaxation thus drives each sector population
towards its equilibrium value in the collective field.
Unlike in our first model, these equilibrium occupations
depend explicitly on the exchange statistics.

To see how this dependence enters the dynamics,
we introduce $j=\beta J$ and
$Y_k=\sum_s e^{kjp_s}$.
For the statistical families considered here,
in which all sectors share the same pair and
three-cycle expectations, the normalized trimer
partition function takes the form
\begin{align}
z_{\rm th}(\bm p)
&=a_0Y_1^3+c_2\sinh(2K)Y_1Y_2
\nonumber\\
&\quad+\frac{2c_3}{3}
[\cosh(2K)-\cosh K]Y_3,
\label{eq:thermalZ}
\end{align}
where $K=\beta g$ and $a_0$ is defined below
Eq.~\eqref{eq:trimerpartition}.
The equilibrium occupations are obtained from
\begin{equation}
P_s^{\rm eq}(\bm p)
=\frac{1}{3j}
\frac{\partial\ln z_{\rm th}(\bm p)}
{\partial p_s}.
\label{eq:thermalPeqZ}
\end{equation}

The three contributions to
Eq.~\eqref{eq:thermalZ} have the same origin
as those in the isolated trimer partition function
of Eq.~\eqref{eq:trimerpartition}.
In particular, the three-cycle expectation now
enters the population dynamics itself, rather
than merely determining the physical signatures
of temporal order.

We compare the eighteen-color generalized family
with the three pair-matched ordinary systems
identified in Sec.~\ref{sec:thermo}.
All four systems have the same Hamiltonian form,
coupling strengths, periodic conversion and
thermal relaxation prescription.
Since their pair characters are identical,
the difference in their population dynamics
arises entirely from the three-cycle contribution
to the partition function.

As in our first model, we can understand the
emergence of temporal order by examining the
evolution of the polarization over one driving
period. For configurations with one predominantly
occupied sector and equal populations in the
remaining two sectors, the dynamics in the
rotating frame reduces to a scalar map,
\begin{equation}
M_{n+1}=\mathcal F_{\rm th}(M_n).
\label{eq:thermalmap}
\end{equation}
This map is obtained by combining the imperfect
conversion pulse with the thermal relaxation
described by Eq.~\eqref{eq:thermalMF}.

Figure~\ref{fig:thermalclock}(b) shows the resulting
map for the generalized and ordinary systems.
Whenever the map lies above the diagonal,
thermal relaxation more than compensates for
the polarization lost during conversion, resulting
in an increase in polarization over successive
driving periods. Below the diagonal, the
polarization decreases.

For all three ordinary systems, the map lies
below the diagonal for every $M>0$, and the
polarization therefore decays to zero.
For generalized exchange, however, the enhanced
tendency towards sector polarization produces
two additional intersections with the diagonal.
The first, at $M\simeq0.22$, separates the
basins of attraction of the ordered and disordered
states along the symmetric population line.
The second, at $M_*\simeq0.55$, corresponds
to a stable ordered state.
Numerical stability analysis also confirms that
the ordered state is stable against perturbations
away from the symmetric population line.

The resulting dynamics is illustrated in
Fig.~\ref{fig:thermalclock}(c), where all four
systems start from the same fully polarized
sector configuration.
The internal states may be prepared thermally,
conditioned on the initial sector occupation,
for example by applying a strong sector-polarizing
field before initiating the drive.
The subsequent population dynamics is independent
of the initial internal-state preparation.

While all three ordinary systems relax towards
equal sector populations, the generalized system
retains a finite polarization.
In the laboratory frame, the predominantly occupied
sector changes after every driving period, giving
rise to the period-tripled response shown in
the inset of Fig.~\ref{fig:thermalclock}(c).

Thus, generalized exchange sustains temporal
order in a regime where none of the pair-matched
ordinary systems sustains order from the same
initial configuration.

\subsection{Phase diagram and stability of temporal order}

\begin{figure*}[t]
\centering
\includegraphics[width=0.8\textwidth]
{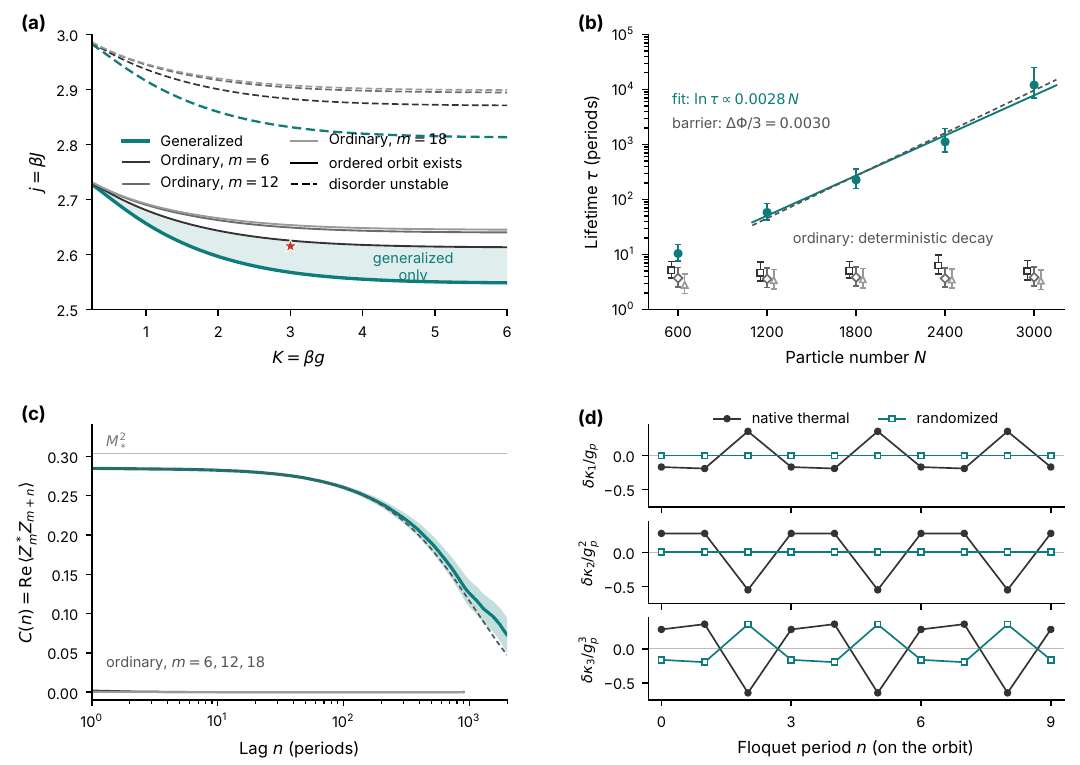}
\caption{
Stability and exchange signatures of thermal
temporal order.
(a) Mean-field phase diagram for the generalized family
and the three pair-matched ordinary systems.
Solid lines denote the onset of ordered solutions on
the symmetric population line, while dashed lines
denote the loss of stability of the disordered state.
The shaded region indicates where generalized exchange
sustains temporal order from a fully polarized
configuration while the ordinary systems relax to
disorder from the same configuration.
The star marks the parameters used in Fig.~\ref{fig:thermalclock}.
(b) Lifetime of temporal order as a function of
system size at the working point.
The initial sector occupations are sampled
independently with dominant-sector probability
$x_0=0.701$.
The lifetime is defined by the first loss of
dominance of the initially occupied sector in
the rotating frame.
The solid line is an exponential fit, while the
dashed line indicates the reference slope obtained
from the equilibrium relaxation barrier.
(c) Ensemble-averaged rotating-frame autocorrelation
of the complex order parameter for $N=2400$.
The plateau lies slightly below the mean-field
reference $M_*^2$ due to finite-size effects.
Shaded bands indicate standard errors.
(d) Stroboscopic exchange-energy cumulants of
a separate probe consisting of $24$ particles
sampled from distinct trimers, evaluated using
conditional Gibbs states in the fields of the
mean-field ordered orbit.
The cumulants are measured relative to their
temporal averages and expressed in units of
$g_p^r$, where $g_p$ is the probe exchange coupling.
Independent randomization of the internal states
recovers the original exchange-masking hierarchy.
}
\label{fig:thermalstability}
\end{figure*}

Unlike our first model, where the polarization
vanishes continuously at the transition,
the thermal model exhibits a discontinuous onset
of temporal order.
The ordered and disordered states can coexist
as stable solutions of the mean-field dynamics,
as seen directly from the polarization map in
Fig.~\ref{fig:thermalclock}(b).

Figure~\ref{fig:thermalstability}(a) shows the
phase diagram obtained by varying the exchange
coupling $K$ and the collective interaction $j$.
For each statistical family, the appearance of
an ordered solution precedes the instability of
the disordered state, resulting in a region of
bistability.

The enhanced thermodynamic preference for
homogeneous trimers under generalized exchange
reduces the collective interaction required
to sustain temporal order.
Consequently, there exists a region, shaded in
Fig.~\ref{fig:thermalstability}(a), in which
generalized exchange sustains temporal order
from a polarized configuration while all three
pair-matched ordinary systems relax to disorder.
For example, at $K=3$, this region extends approximately
from $j=2.567$ to $j=2.625$, while at $j=2.615$ it spans
a broader range of exchange couplings,
$1.6\lesssim K\lesssim 4.6$.
The distinction observed in Fig.~\ref{fig:thermalclock}
is therefore not restricted to a single parameter point.

The bistability can be understood by expressing the
thermal relaxation dynamics as
\begin{equation}
\dot p_s=-\frac{\nu}{3j}\frac{\partial\Phi}{\partial p_s},
\qquad
\Phi(\bm p)=\frac{3j}{2}\sum_s p_s^2-\ln z_{\rm th}(\bm p).
\label{eq:thermalpotential}
\end{equation}
The ordered and disordered configurations correspond
to distinct minima of the relaxation potential $\Phi$ \cite{cuffpotts}.
Temporal order is sustained when relaxation towards
the ordered minimum compensates for the polarization
lost during each conversion pulse.

At finite system sizes, fluctuations in the
sector occupations can eventually drive the
system out of the basin of attraction of the
ordered state.
We investigate this effect by simulating the
stochastic thermal updates of individual trimers
together with the imperfect periodic conversion.

Figure~\ref{fig:thermalstability}(b) shows the
lifetime of temporal order, defined as the time
at which the initially dominant sector ceases
to be the most populated sector in the rotating
frame.
For the generalized system, the lifetime grows
rapidly with system size, reaching approximately
$10^4$ driving periods for $N=3000$.
The numerical results are consistent with an
exponential dependence,
\begin{equation}
\tau/T\sim e^{\alpha N},\hspace{0.3cm}
\alpha=0.0028\pm0.0003.
\label{eq:thermallifetime}
\end{equation}

The increase in lifetime can be understood from the
relaxation potential introduced above.
For the generalized system, fluctuations must overcome
a finite barrier to destroy the ordered state, becoming
increasingly unlikely as the system size increases \cite{hanggi}.
The equilibrium barrier provides a reference exponent
$\Delta\Phi/3\simeq 0.0030$, comparable to the value
obtained from the driven dynamics.
This is consistent with the long relaxation
stage considered here ($\nu t_r=30$), during which
the polarization relaxes almost completely towards
the minimum of $\Phi$ before the next conversion pulse.

In contrast, the ordinary systems do not require
fluctuations to destroy temporal order. Their
polarization decreases after each driving period
even in the thermodynamic limit. Consequently,
increasing the system size does not protect
temporal order in these systems.

The persistence of temporal order is also reflected
in the rotating-frame autocorrelation
\begin{equation}
C(n)=\mathrm{Re}
\left\langle
\widetilde Z_l^*\widetilde Z_{l+n}
\right\rangle,
\label{eq:thermalcorrelation}
\end{equation}
where $\widetilde Z_n=\omega^{-n}Z(nT)$, and the
average is taken over time origins and independent
realizations. This quantity measures how long the
system retains memory of its temporal phase.
As shown in Fig.~\ref{fig:thermalstability}(c),
this memory persists over hundreds of driving
periods for generalized exchange, whereas it is
lost within a few periods for ordinary exchange.

Interestingly, fluctuations can also have the
opposite effect. Although the disordered state
is locally stable in the thermodynamic limit,
finite-size fluctuations can drive the system
towards the ordered state. Indeed, starting from
uniform sector populations, we observe spontaneous
polarization in individual realizations of the
generalized system. This observation is consistent with the relaxation
potential, for which the ordered minimum is deeper
than the disordered minimum at the parameters
considered here.
These results, along with the robustness of
temporal order against conversion errors, are
discussed in Appendix~\ref{app:thermalstability}
of the Supplemental Material.

\subsection{Exchange signatures of thermal temporal order}

Having established that generalized exchange can
stabilize temporal order, we now ask how this order
manifests itself in exchange measurements.

Interestingly, the exchange processes responsible for
stabilizing temporal order need not distinguish its
temporal phases.
Since all three sectors share the same pair and
three-cycle expectations, the conditional equilibrium
exchange-energy distribution of a trimer is insensitive
to which sector is predominantly occupied.

To detect temporal order, we instead consider
an exchange probe consisting of $N_c$ particles
sampled from distinct trimers, with Hamiltonian
\begin{equation}
H_{\rm probe}
=-g_p\sum_{i=1}^{N_c-1}\R_{i,i+1}.
\label{eq:thermalprobe}
\end{equation}

Unlike in our first model, the conditional thermal
preparation generates nonuniform internal populations,
allowing even the lower energy cumulants to distinguish
the temporal phases.
However, independently randomizing the internal states
of the probe particles, without changing their sector
occupations, recovers the original hierarchy, as shown
in Fig.~\ref{fig:thermalstability}(d).
The first two energy cumulants become stationary,
while the third retains its period-tripled response.

The trimer model is the simplest realization of a more
general construction.
For statistical sectors with exchange masking order
$k_*$, the thermal relaxation protocol can be extended
to clusters of size $3\leq\ell<k_*$.
Exchange processes involving up to $\ell$ particles
then enter the relaxation dynamics without breaking
the thermodynamic equivalence of the sectors.
Moreover, for a fixed nonzero pair character,
Eq.~\eqref{eq:ordinaryhigher} restricts the higher-cycle
expectations of ordinary systems to a finite set of
possibilities.
This opens up the possibility of exploiting higher-order
exchange processes to stabilize temporal order in larger
clusters, although constructing suitable statistical
families and implementing their thermal relaxation
become increasingly challenging.

The present model thus illustrates two distinct roles
of higher-order exchange processes.
Three-particle exchange enhances the tendency towards
sector polarization without favoring any particular
sector, thereby stabilizing temporal order.
Four-particle exchange, on the other hand, distinguishes
the sectors and reveals temporal order through the
third energy cumulant of the randomized probe.
Generalized exchange statistics can therefore control
not only how temporal order manifests itself in physical
observables, but also whether it can be sustained
in the first place.

\section{Discussion and conclusion}
\label{sec:discussion}

In this work, we have explored what generalized particle
exchange statistics can achieve in a time crystal beyond
ordinary bosonic and fermionic exchange.
Motivated by paraparticles, we first constructed a
dissipative time crystal in which the mean exchange
energy can remain stationary while its higher cumulants
exhibit subharmonic oscillations.
Although the exchange Hamiltonian contains only pairwise
interactions, higher energy cumulants probe exchange
processes involving more particles.
For independently and uniformly populated internal states,
ordinary exchange restricts the first responding cumulant
of a uniform exchange chain to the mean or variance.
Generalized exchange removes this restriction, allowing
the first responding cumulant to be chosen at arbitrarily
high order, independently of the time-crystalline period.
In practice, accessing higher orders requires larger
internal dimensions and increasingly sensitive measurements.

We further showed that exchange statistics can influence
the stability of temporal order itself. Although the
microscopic Hamiltonian contains only pairwise exchange,
higher-order exchange processes generate effective
multiparticle interactions between sector occupations.
This allows us to construct a thermal Floquet system
that sustains period-tripled order in a regime where
all pair-matched ordinary systems relax to disorder
from the same polarized configuration under identical
driving and relaxation. While the mean-field dynamics is bistable,
finite-size simulations reveal spontaneous polarization
from disorder and lifetimes of temporal order consistent
with exponential scaling with system size.

Interestingly, the exchange processes that stabilize
temporal order need not distinguish its temporal phases.
Clusters smaller than the exchange masking order are
thermodynamically equivalent across the sectors, while
exchange measurements involving more particles can
distinguish them. Generalized exchange thus allows
different orders of exchange to control the stability
and detection of temporal order. These distinctions
are specific to the physical conditions considered here:
ordinary systems with sector-dependent internal
preparations or independently engineered multiparticle
interactions could reproduce the corresponding effects.

Recent analog simulations of paraparticle exchange
and exclusion statistics using superconducting qubits
\cite{kimpara} motivate exploring these phenomena on
programmable quantum platforms \cite{midtcs}.
A quantum collision-model construction of the collective
relaxation in our first model is presented in
Sec.~\ref{app:collisions} of the Supplemental Material,
where repeated interactions with ancillary qubits
generate the desired dissipative dynamics
\cite{cattaneo2021,cattaneo2023}.
The exchange-energy cumulants can be accessed through
interferometric measurements of the cluster energy,
although resolving higher cumulants places increasing
demands on measurement statistics.
For the thermal clock, independent randomization of the
internal states at readout recovers the masking hierarchy.
Odd-cycle exchange measurements offer a complementary,
though representation-dependent, probe under less
restrictive preparation conditions.

An interesting direction for future work is to investigate
whether analogous phenomena can emerge in systems of
intrinsic paraparticles, rather than through encoded
exchange rules \cite{schuricht}.
It also remains to be explored whether statistics-dependent
temporal order can be stabilized through local interactions
and physically motivated thermal reservoirs, without the
collective feedback employed here.
More broadly, the emergence of effective multiparticle
interactions from generalized exchange suggests that
particle statistics can provide an additional means of
controlling collective phenomena, both in and out of
equilibrium.

\begin{acknowledgments}
The author thanks Sayan Choudhury for insightful discussions
and valuable feedback on the manuscript, and Ben DalFavero
for fruitful discussions and for suggesting the use of
quantum collision models to implement the engineered
dissipation.
Generative AI tools (OpenAI's ChatGPT and Anthropic's Claude)
were used to assist in checking analytical derivations,
developing numerical codes, and editing the manuscript.
\end{acknowledgments}

\nocite{hoeffding,odonnellwright,childs,borwein,ciccarello2022,ekert,brun,dorner2013,mazzola2013,wupotts,wustanley,gillespie}
\bibliographystyle{apsrev4-2}
\bibliography{references}
\end{document}


\title{Supplemental Material for ``Encoded Parastatistical Time Crystals''}
\author{Nakshatra Gangopadhay}
\affiliation{Department of Physics and Astronomy, Michigan State University, East Lansing, Michigan 48824 USA}
\date{November 30, 2026}
\maketitle

\setcounter{figure}{0}
\setcounter{table}{0}
\renewcommand{\thefigure}{S\arabic{figure}}
\renewcommand{\thetable}{S\arabic{table}}
\nocite{bukov,watanabe,wilczek,shapere,khemani,else2016,vonkeyserlingk,yao,elseprethermal,machadoprethermal,zhangdtc,choidtc,kyprianidis,randall,review,surace,pizzin,pizzi,liurydberg,gossqutrit,maqudit,biswascentral,biswasspin,mishrachoudhury,gong,mcginley,machado,gambetta,lazarides,oberreiter2019,yaoclassical,riera,oberreiter2021,kessler,yithomas,jara,anisur,bomantara,chew,potter,po,will,willpara,wang,kimpara,green,messiah,ohnuki,lechner,thoma,gorini,lindblad,kurtz,foundation,vershik,tichy,shchesnovich,menssen,brod,pont,kastoryano,chensampler,cuffpotts,hanggi,midtcs,cattaneo2021,cattaneo2023,schuricht,hoeffding,odonnellwright,childs,borwein,ciccarello2022,ekert,brun,dorner2013,mazzola2013,wupotts,wustanley,gillespie}
\appendix

\section{Collective population dynamics}
\label{app:countdetails}

In this section, we derive the population dynamics
of our first Floquet model and examine the stability
and finite-size persistence of its time-crystalline phase.

\subsection{Equations of motion}

Both the alignment and exchange interactions conserve
the number of particles in each statistical sector,
so that $[H_0,N_s]=0$. The population dynamics is
therefore entirely governed by the dissipative jumps.
For a jump converting a particle from sector $t$ to
sector $u$, we have
\begin{equation}
[N_s,L_{i,t\to u}]
=(\delta_{su}-\delta_{st})L_{i,t\to u}.
\end{equation}
More generally, using the jump operators in
Eq.~\eqref{eq:L}, the adjoint Lindblad equation
for an arbitrary function of the occupations gives
\begin{align}
\mathcal L_0^\dagger f(\bm N)
={}&\sum_{s\ne t}\frac{\gamma}{N}
N_t[N_s-N_t+1]_+\nonumber\\
&\times[f(\bm N+\bm e_s-\bm e_t)-f(\bm N)],
\end{align}
where $\bm e_s$ denotes the unit vector associated
with sector $s$. Thus, the occupation probabilities
evolve exactly according to the classical transition
rates in Eq.~\eqref{eq:rate}, irrespective of the
exchange statistics and the internal state of the
particles.

In the thermodynamic limit, fluctuations in the
intensive populations $p_s=n_s/N$ vanish over finite
time intervals for initially concentrated populations
\cite{kurtz}. The resulting population equations are
\begin{equation}
\dot p_s=\gamma\sum_{t\ne s}
\min(p_s,p_t)(p_s-p_t),
\end{equation}
which favor the transfer of particles from less
populated to more populated sectors.

In contrast, imperfect conversion suppresses
population differences. In the rotating frame,
the conversion pulse transforms the populations as
\begin{equation}
p_s\longrightarrow rp_s+\frac{1-r}{q},
\qquad r=1-\frac{qe}{q-1}.
\end{equation}
The competition between these two processes determines
the existence of temporal order.

\subsection{Emergence and stability of the polarized state}
\label{app:stability}

For $r>0$, both relaxation and conversion preserve
the relative ordering of the populations in the
rotating frame. Introducing the population imbalance
$M=1-q\min_s p_s$, the recurrence relation in
Eq.~\eqref{eq:map} can be solved by considering
its inverse, giving
\begin{equation}
\frac{1}{M_n}
=\left(\frac ar\right)^n\frac{1}{M_0}
+(1-a)\sum_{j=0}^{n-1}\left(\frac ar\right)^j,
\label{eq:sol}
\end{equation}
where $a=e^{-G}$ and $M_0>0$.
For $r>a$, the imbalance approaches the stationary
value $M_*=(r-a)/[r(1-a)]$. For $0<r<a$, it
vanishes exponentially, while at the transition
$r=a$, we obtain the algebraic decay $M_n\sim n^{-1}$.

To understand the population distribution in the
ordered phase, let us arrange the populations as
$p_1\leq\cdots\leq p_q$ and introduce the differences
$d_i=p_{i+1}-p_i$. Their evolution during relaxation
is governed by
\begin{align}
\dot d_i&=\gamma A_i d_i,\\
A_i&=2\sum_{j=1}^i p_j-1+(q-i)(p_i+p_{i+1}).
\end{align}
The growth coefficients satisfy
\begin{equation}
A_{i+1}-A_i=(q-i)d_i+(q-i-1)d_{i+1}\geq0.
\end{equation}
Thus, relaxation preferentially amplifies the
difference between the two largest populations,
whereas conversion reduces all population
differences by the same factor.

For an initially unique largest population,
we have
\begin{equation}
\frac{d}{dt}\ln\left(\frac{d_j}{d_{q-1}}\right)
\leq-\gamma d_{q-1}
\end{equation}
during relaxation, for $j<q-1$ and $d_j>0$.
Since these ratios cannot increase,
$d_{q-1}$ remains at least a finite fraction of
$p_q-p_1\geq M/(q-1)$.
In the ordered phase, $M$ remains bounded away
from zero at late times, and the integral of
$d_{q-1}$ over successive relaxation intervals
therefore diverges.

Consequently, the differences between the minority
populations vanish, and the stationary distribution
in the rotating frame takes the form
\begin{equation}
\begin{aligned}
p_q&=x=\frac{1+(q-1)M_*}{q},\\
p_1=\cdots=p_{q-1}&=b=\frac{1-M_*}{q}.
\end{aligned}
\end{equation}
This explains the emergence of a single dominant
sector with equally populated minority sectors.

Linearizing about this distribution, we find that
perturbations of the overall polarization and
perturbations among the minority populations
both evolve during relaxation with growth rate
$\gamma(1-2M)$. Including the conversion pulse,
the Floquet multipliers of the ordered and uniform
solutions are $a/r$ and $r/a$, respectively.
The ordered solution therefore becomes stable
precisely when the uniform solution becomes unstable.
Initial configurations with exactly equal largest
populations are exceptional, since the dynamics
preserves these equalities.

\subsection{Persistence of temporal order at finite system sizes}
\label{app:retention}

At finite system sizes, the population dynamics
is described by the Floquet matrix
$F=e^{GQ}B_N$, where $Q=W/\gamma$ generates
relaxation and $B_N$ describes the independent
conversion of particles (see Numerical Methods).
For $0<e<1$, this matrix has strictly positive
entries and hence a unique stationary distribution,
which, by symmetry, does not favor any particular
sector.

Although the system eventually loses memory of
its initial temporal phase, the corresponding
timescale increases rapidly with system size.
For instance, the spectral relaxation time
$\tau_{\rm spec}=-T/\ln|\lambda_2|$, where
$|\lambda_2|$ is the largest nonstationary
eigenvalue modulus of $F$, increases from
$\tau_{\rm spec}/T\simeq4.2$ to $10.7$, $47.7$,
and $193.1$ for $N=4$, $8$, $16$, and $24$,
respectively, at $e=0.25$ and $G=2$.

For sufficiently weak conversion errors and strong
relaxation, we can establish a sufficient condition
for exponentially long retention of temporal order.
Suppose that initially at most $\delta N$ particles
occupy incorrect sectors, and choose a threshold
$\delta'$ satisfying
\begin{equation}
\delta+e<\delta'<\frac12.
\end{equation}
Since the conversion errors are independent,
Hoeffding's inequality \cite{hoeffding} bounds the probability
of exceeding $\delta'N$ incorrect occupations
after conversion by $e^{-Nc_k}$, where
\begin{equation}
c_k=2(\delta'-\delta-e)^2.
\end{equation}

During relaxation, the expected sector contains
at least $(1-\delta')N$ particles.
For sufficiently large $N$, particles cannot leave
this sector, and the rate at which the $d$ incorrectly
converted particles return to it satisfies
\begin{equation}
\Gamma_{\rm ret}(d)\geq\gamma(1-2\delta')d.
\end{equation}
We can therefore bound the remaining errors by
a binomial comparison process with survival
probability $u=e^{-G(1-2\delta')}$.
Provided $\delta'u<\delta$, the probability that
relaxation fails to restore the initial degree
of polarization is bounded by $e^{-Nc_r+o(N)}$,
where
\begin{equation}
c_r=\frac{2(\delta-\delta'u)^2}{\delta'}.
\end{equation}

Combining the two failure probabilities, the
first stroboscopic time $\tau_N$ at which more
than $\delta N$ particles occupy incorrect sectors
satisfies
\begin{equation}
\Pr(\tau_N\leq nT)
\leq n\left(e^{-Nc_k+o(N)}+e^{-Nc_r+o(N)}\right).
\end{equation}
Thus, for $0<c<\min(c_k,c_r)$, the probability
of losing the expected polarization within
$e^{cN}$ periods vanishes as $N\to\infty$.
For example, choosing $e=0.1$, $G=8$,
$\delta=0.02$, and $\delta'=0.2$ gives
$c_k\simeq0.0128$ and $c_r\simeq0.00337$.

Physically, exponential retention arises because
relaxation can correct an extensive number of
conversion errors, while fluctuations in the
number of errors are subextensive.
The above sufficient condition does not cover
the parameters $e=0.25$ and $G=2$ considered in
Fig.~\ref{fig:phase}(d), for which the persistence
of temporal order is investigated numerically.

\section{Exchange observables and energy fluctuations}

\subsection{Distinguishing statistical sectors through exchange}
\label{app:indistinguishability}

Let us consider $n$ particles occupying a statistical
sector $s$, with independently and uniformly populated
internal states. We wish to distinguish the statistical
sectors through particle exchange, without directly
measuring the sector or color labels.

Since successive pair exchanges generate permutations,
the Kraus operators describing an exchange-only
measurement can be expressed as
\begin{equation}
K_\alpha^{(s)}
=\sum_{\pi\in S_n}a_{\alpha,\pi}\rho_s(\pi),
\label{eq:instr}
\end{equation}
where $\rho_s(\pi)$ implements the permutation $\pi$
in sector $s$. The coefficients $a_{\alpha,\pi}$
are independent of the sector, and the operators
satisfy the completeness condition in each sector.

For uniformly populated internal states, the probability
of obtaining outcome $\alpha$ is
\begin{align}
p_s(\alpha)
&=\frac{1}{m^n}
\tr\left(K_\alpha^{(s)\dagger}K_\alpha^{(s)}\right)
\nonumber\\
&=\frac{1}{m^n}\sum_{\pi,\sigma}
a_{\alpha,\pi}^*a_{\alpha,\sigma}
\chi_s(\pi^{-1}\sigma),
\label{eq:instrprob}
\end{align}
where $\chi_s(\pi)=\tr\rho_s(\pi)$.

Thus, the information accessible through exchange
measurements is entirely contained in the permutation
expectation values. This also holds for successive
measurements, since products of the corresponding
Kraus operators are again linear combinations of
permutations.

Since every permutation decomposes into disjoint
cycles, whose expectations multiply for independently
populated internal states, all permutation expectations
on $n$ particles are determined by the cycle
expectations $c_{k,s}$ with $k\leq n$.
Consequently, two sectors with identical cycle
expectations through order $k_*-1$ cannot be
distinguished by exchange measurements involving
fewer than $k_*$ particles. They can, however, be
distinguished by measuring a $k_*$-particle cycle
if their expectations differ at this order
(see Appendix~\ref{app:circuit}).
This establishes the minimum detection order
introduced in the main text. Related permutation-based
measurements have been employed in quantum spectrum
testing \cite{odonnellwright,childs}.

\subsection{Effect of imperfect conversion}
\label{app:ensemble}

In the presence of conversion errors, the particles
are distributed among different statistical sectors.
To determine the resulting exchange signatures,
we must therefore account for the probability of
the exchanged particles belonging to the same sector.

Let $v_{\bm n}$ denote the probability of finding
the system with occupations $\bm n=(n_1,\ldots,n_q)$.
For a permutation-symmetric, sector-diagonal
preparation with uniformly populated colors,
the density matrix takes the form
\begin{equation}
\rho(v)=\sum_{\bm n}v_{\bm n}
\frac{\Pi_{\bm n}}{m^N\Omega_{\bm n}},
\qquad
\Omega_{\bm n}=\frac{N!}{\prod_s n_s!},
\label{eq:ensemble}
\end{equation}
where $\Pi_{\bm n}$ projects onto the corresponding
occupation subspace.

This form is preserved by the Floquet dynamics.
The Hamiltonian conserves the occupations and
therefore commutes with $\rho(v)$, while conversion
and relaxation act trivially on the colors and
treat all particle positions equivalently.

A cyclic exchange involving $k$ particles contributes
to its expectation value only when all $k$ particles
occupy the same sector. Otherwise, the exchange
changes their sector configuration and has a
vanishing trace in the above ensemble.
The probability of selecting $k$ particles from
sector $s$ is $(n_s)_k/(N)_k$, where
$(n)_k=n(n-1)\cdots(n-k+1)$.
We consequently obtain
\begin{equation}
\langle C_k\rangle
=\sum_s c_{k,s}
\left\langle\frac{(N_s)_k}{(N)_k}\right\rangle.
\label{eq:finitechar}
\end{equation}

In the thermodynamic limit, this expression reduces
to $\langle C_k\rangle=\sum_s p_s^k c_{k,s}$.
On the ordered orbit, the expectation in temporal
phase $s$ is therefore
\begin{equation}
\langle C_k\rangle_s
=b^k\sum_t c_{k,t}+(x^k-b^k)c_{k,s},
\end{equation}
where $x$ and $b$ are the populations of the
dominant and minority sectors, respectively.

Imperfect conversion thus reduces the exchange
contrast by a factor $x^k-b^k$, without changing
the minimum detection order in the ordered phase.

The same argument extends to permutations containing
several disjoint cycles, whose color expectations
multiply for a given sector configuration.
If all sectors have identical cycle expectations
below order $k_*$, permutations containing only
such cycles remain insensitive to a relabeling
of the sector occupations. The indistinguishability
argument of the preceding subsection therefore
also applies to exchange instruments constructed
from the full exchange operators $\R$ in the
mixed-sector Hilbert space.

At finite system sizes, this statement compares
symmetry-related temporal phases at the same stage
of polarization decay. Exchange expectation values
may evolve as temporal order decays, even in the
absence of a subharmonic response.

\subsection{Hierarchy of exchange-energy cumulants}
\label{app:energymoments}

The above results suggest an interesting possibility:
temporal order may be invisible in the mean exchange
energy, which involves only pair exchanges, but
visible in its fluctuations.

To understand this, let us consider the exchange
Hamiltonian of an open chain of $N_c$ particles,
\begin{equation}
H_{\rm ex}^{(N_c)}
=-g\sum_{i=1}^{N_c-1}\R_{i,i+1}.
\end{equation}
Its $r$th moment is given by
\begin{equation}
\left\langle(H_{\rm ex}^{(N_c)})^r\right\rangle
=(-g)^r\sum_{i_1,\ldots,i_r}
\left\langle
\R_{i_1,i_1+1}\cdots\R_{i_r,i_r+1}
\right\rangle.
\label{eq:energymoment}
\end{equation}

Although the Hamiltonian contains only pairwise
exchange interactions, products of exchange
operators on neighboring bonds generate cyclic
exchanges involving more particles.
For instance, $\R_{12}\R_{23}$ generates a
three-particle cycle, while
$\R_{12}\R_{23}\R_{34}$ generates a four-particle
cycle. Higher moments of the exchange energy
therefore probe increasingly collective
exchange processes.

More generally, a product of $r$ pair exchanges
cannot generate a cycle involving more than
$r+1$ particles. Thus, if the cycle expectations
of the statistical sectors coincide through
order $k_*-1$, all energy moments of order
$r<k_*-1$ are identical in the different
temporal phases.

The first moment that can distinguish these phases
is of order $r=k_*-1$. To generate a $k_*$-particle
cycle at this order, each of the $k_*-1$ bonds
connecting a contiguous interval of $k_*$ particles
must appear exactly once.

For $N_c\geq k_*$, there are $N_c-k_*+1$
such intervals. Furthermore, every ordering of
the $k_*-1$ distinct bonds generates a $k_*$-cycle.
The resulting permutations have identical
expectation values in the ensemble considered
above, so each interval contributes
$(k_*-1)!$ terms sensitive to the first
differing cycle expectation.

All remaining terms contain shorter cycles and
are identical in the different temporal phases.
Denoting the difference between two phases by
$\delta$, we obtain
\begin{align}
\delta\left\langle(H_{\rm ex}^{(N_c)})^{k_*-1}\right\rangle
={}&(-g)^{k_*-1}(N_c-k_*+1)\nonumber\\
&\times(k_*-1)!\,
\delta\langle C_{k_*}\rangle.
\label{eq:energymomentcontrast}
\end{align}

Since all lower moments coincide, the first
nonzero cumulant difference is simply the
corresponding moment difference. Using the
exchange contrast derived above, we obtain
\begin{align}
\delta\kappa_r&=0,\qquad r<k_*-1,\\
\delta\kappa_{k_*-1}
&=(-g)^{k_*-1}(N_c-k_*+1)\nonumber\\
&\quad\times(k_*-1)!(x^{k_*}-b^{k_*})
\delta c_{k_*}.
\label{eq:cumulantcontrast}
\end{align}
At finite system sizes, the cycle contrast can
instead be evaluated using Eq.~\eqref{eq:finitechar}.

The exchange statistics thus determine how far
one must probe the fluctuations of the energy
before temporal symmetry breaking becomes visible.

The same hierarchy holds for the full Hamiltonian
$H_0$: since the alignment energy commutes with
the exchange Hamiltonian and is invariant under
sector relabeling, the additional terms in its
moments do not distinguish the temporal phases
below order $k_*-1$. The first nonzero cumulant
difference is therefore unchanged, with $N_c=N$.

Finally, since exchange operators on neighboring
bonds do not generally commute, measuring
individual bond energies separately is not
sufficient to reconstruct the energy fluctuations
of the entire chain. An interferometric procedure
for measuring these fluctuations is discussed in
Sec.~\ref{app:readout}.

\section{Engineering statistical sectors}
\label{app:dim}

\subsection{Constructing sectors with a prescribed detection order}

The freedom to choose the sizes of the color groups
allows us to construct statistical sectors that respond
identically to exchanges involving a few particles,
but differently to exchanges involving more particles.
For instance, the six-color sectors
$A=(2,2,2)$ and $B=(3,1,1,1)$, constructed entirely
from positive groups, have identical pair-exchange
expectations $c_2=12/6^2$, but different three-cycle
expectations, $24/6^3$ and $30/6^3$, respectively.

To generalize this construction, we note that for
positive groups, the cycle traces are simply the
moments of the group sizes,
$t_\ell=\sum_\alpha g_\alpha^\ell$.
We therefore seek distributions of group sizes
whose moments coincide up to a prescribed order.
For this purpose, we use the finite-difference
identity \cite{borwein}
\begin{equation}
\sum_{j=0}^k(-1)^j\binom{k}{j}j^\ell=
\begin{cases}
0,&1\leq\ell<k,\\
(-1)^kk!,&\ell=k.
\end{cases}
\end{equation}

We construct one sector using $\binom{k}{j}$
groups of size $j$ for each positive even integer
$j\leq k$, and another using the corresponding
groups for odd $j$.
Both sectors contain $m=k2^{k-2}$ colors.
Their cycle expectations coincide through order
$k-1$, while their $k$-cycle expectations differ
by $(-1)^kk!/m^k$.
The six-color example above corresponds to $k=3$.

To obtain $q$ distinguishable sectors, we combine
$q-1$ copies of these group distributions.
Starting with a sector constructed entirely from
the even distribution, we successively replace
one copy by the odd distribution.
Since the cycle traces are additive over groups,
each replacement changes $t_k$ by the same amount
while leaving all lower-order traces unchanged.

We thus obtain $q$ statistical sectors with
identical cycle expectations through order $k-1$
and distinct expectations at order $k$, using
an internal dimension
\begin{equation}
m=(q-1)k2^{k-2}.
\end{equation}
Combining these sectors with the collective
dynamics of Sec.~\ref{sec:model} gives a time
crystal with period $qT$, whose first responding
energy cumulant is of order $k-1$.
The period of the time crystal and the order
at which it becomes visible in the energy
fluctuations can therefore be chosen independently.

\subsection{Internal dimensions and measurement resources}

While the above construction establishes the
possibility of arbitrarily high detection orders,
smaller internal dimensions can often be obtained
by allowing both positive and negative groups.

\begin{figure*}[!t]
\centering
\includegraphics[width=.86\textwidth]
{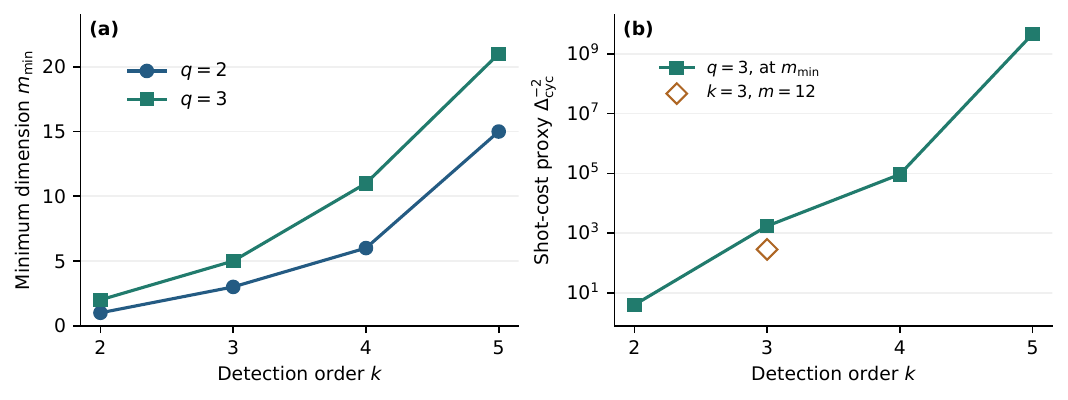}
\caption{
Resource requirements for detecting temporal order
through particle exchange.
(a) Minimum internal dimension required to
distinguish $q$ statistical sectors whose cycle
expectations first differ at order $k$.
(b) Inverse squared measurement contrast for
three statistical sectors at the minimum internal
dimension (filled points), obtained using
controlled-cycle interferometry.
The open point corresponds to a twelve-color
encoding with detection order three.
The results correspond to homogeneous statistical
sectors. Lines are guides to the eye.
}
\label{fig:resources}
\end{figure*}

To determine the minimum dimensions, we enumerate
the signed integer partitions of $m$, which exhaust
the possible normalized characters of involutive
exchange representations at fixed dimension
\cite{lechner}.
For each partition, we calculate the cycle traces
and identify families with identical traces through
order $k-1$ but distinct values of $t_k$.
The resulting minimum dimensions are shown in
Fig.~\ref{fig:resources}(a).

For instance, three statistical sectors with
detection orders three and four require at least
five and eleven colors, respectively.
The latter can be constructed using the signed
group sizes
\begin{align*}
A&=(1,1,1,1,1,1,1,-4),\\
B&=(2,2,1,-3,-3),\\
C&=(3,-3,-2,-2,-1).
\end{align*}
All three sectors have $t_2=-9$ and $t_3=71$,
while their fourth-order traces are $-249$,
$-129$, and $-33$, respectively.
In the main text, we instead use an eighteen-color
encoding that permits comparison with ordinary
exchange statistics having identical pair-exchange
expectations.

Apart from the internal dimension, an important
experimental consideration is the magnitude of
the exchange contrast between temporal phases.
For the controlled-cycle interferometer described
in Appendix~\ref{app:circuit}, the difference in
the positive ancilla outcome probabilities between
two homogeneous sectors is
\begin{equation}
\Delta_{\rm cyc}^{AB}
=\frac12|c_{k,A}-c_{k,B}|.
\end{equation}
Resolving this difference at a fixed signal-to-noise
ratio requires a number of measurements proportional
to $(\Delta_{\rm cyc}^{AB})^{-2}$.

For three statistical sectors, we maximize the
smallest pairwise contrast so that all three
temporal phases can be resolved.
For example, the eleven-color family above gives
a minimum contrast of $48/11^4$.
The largest minimum contrasts obtained from our
enumeration are presented in Table~\ref{tab:cost}.

\begin{table}[h]
\caption{Maximum minimum pairwise contrast for
three homogeneous statistical sectors measured
using controlled-cycle interferometry, together
with the corresponding inverse squared contrast.}
\label{tab:cost}
\begin{ruledtabular}
\begin{tabular}{ccrr}
$k$ & $m$ & $\Delta_{\rm cyc}$ &
$\Delta_{\rm cyc}^{-2}$\\
3 & 5  & $0.024$ & $1.74\times10^3$\\
3 & 12 & $0.05903$ & $2.87\times10^2$\\
4 & 11 & $0.003278$ & $9.30\times10^4$\\
5 & 21 & $1.469\times10^{-5}$ & $4.63\times10^9$\\
\end{tabular}
\end{ruledtabular}
\end{table}

As illustrated in Fig.~\ref{fig:resources},
both the internal dimension and the sampling
resources increase rapidly with the detection
order for the examples considered here.
Interestingly, increasing the internal dimension
beyond its minimum value can improve the exchange
contrast considerably.
Thus, minimizing the number of colors need not
minimize the resources required to observe
temporal order.

In the presence of imperfect conversion, the
contrast is further reduced by the factor
$x^k-b^k$, as derived in
Appendix~\ref{app:ensemble}.
Since this factor vanishes linearly near the
transition in our first model, the sampling
estimate grows as $(e_c-e)^{-2}$.

These results illustrate the experimental cost
of accessing progressively higher-order exchange
processes. They are estimates for a particular
measurement protocol rather than fundamental
lower bounds on the resources required to detect
temporal order.

\subsection{Occupation statistics}

The hierarchy of exchange responses also has
an interesting interpretation in terms of
occupation statistics.
Let $d_{n,s}$ denote the dimension of the
exchange-invariant internal subspace for $n$
particles occupying the same spatial mode.
A positive group of size $g_\alpha$ contributes
$g_\alpha^n$ internal configurations, whereas
a negative group admits at most one particle.
The corresponding occupation-generating function
is therefore
\begin{equation}
\begin{aligned}
\sum_{n\geq0}d_{n,s}z^n
&=\prod_{\eta_\alpha=+1}(1-g_\alpha z)^{-1}
\prod_{\eta_\alpha=-1}(1+g_\alpha z)\\
&=\exp\left(\sum_{k\geq1}
\frac{t_{k,s}}{k}z^k\right).
\end{aligned}
\label{eq:gen}
\end{equation}
For ordinary bosons and fermions with $m$ colors,
this reduces to $(1-z)^{-m}$ and $(1+z)^m$,
respectively.
Interestingly, sectors with identical cycle traces
through order $k-1$ also have identical occupation
dimensions for fewer than $k$ particles.
For instance, the five-color sectors in
Fig.~\ref{fig:exchange_rules}(b) all have
$d_2=16$, while their three-particle occupation
dimensions are $42$, $44$, and $48$.
The statistical sectors can therefore accommodate
the same number of internal states for a few
particles, while differing when more particles
occupy the same spatial mode.

\section{Statistics versus internal preparation}
\label{app:robustness}

The exchange expectations depend on both the
exchange rules and the preparation of the internal
states. While uniform color populations allow us
to isolate the effects of particle statistics,
it is interesting to examine how these effects
manifest themselves under more general preparations.

\subsection{Exchange measurements with common internal states}
\label{app:commonprep}

Let us consider particles independently prepared
in the same internal state $\sigma$ in every
statistical sector. The ensemble in
Eq.~\eqref{eq:ensemble} can then be generalized to
\begin{equation}
\rho(v,\sigma)=\sum_{\bm n}v_{\bm n}
\frac{\Pi_{\bm n}^{\rm sec}}{\Omega_{\bm n}}
\otimes\sigma^{\otimes N},
\label{eq:commonensemble}
\end{equation}
where $\Pi_{\bm n}^{\rm sec}$ projects onto the
sector configurations with occupations $\bm n$.
In our first model, conversion and relaxation
act only on the sector labels and therefore
leave $\sigma$ unchanged.

For ordinary exchange, we can write
$R_s=P(\id-2F_s\otimes F_s)$, where $P$
interchanges the colors and $F_s$ projects onto
the fermionic colors. Provided that $\sigma$
does not mix bosonic and fermionic colors in
any sector, the exchange Hamiltonian also
preserves the ensemble in
Eq.~\eqref{eq:commonensemble}.

Denoting the eigenvalues of $\sigma$ by $w_i$,
the expectation of a cyclic exchange within
a sector is
\begin{equation}
\langle C_k\rangle=\sum_i\eta_i^{k-1}w_i^k.
\end{equation}
Interestingly, the exchange signs drop out for
odd cycles, giving
$\langle C_{2j+1}\rangle=\tr\sigma^{2j+1}$,
irrespective of the division of colors into
bosonic and fermionic subspaces.
Including the distribution of particles among
the sectors, we obtain, for instance,
\begin{equation}
\langle C_3\rangle
=\tr\sigma^3\sum_s
\left\langle\frac{(N_s)_3}{(N)_3}\right\rangle.
\label{eq:commoncycle}
\end{equation}
Although the sector populations cycle in time,
this expression is invariant under a relabeling
of the sectors. Ordinary odd-cycle exchange
therefore cannot distinguish the temporal phases
under this common internal preparation.

For generalized exchange, however, a common
color-diagonal state gives
\begin{equation}
c_{k,s}(\sigma)
=\sum_\alpha\eta_\alpha^{k-1}
[\tr(\Pi_{\alpha,s}\sigma)]^k,
\end{equation}
where $\Pi_{\alpha,s}$ projects onto the colors
belonging to group $\alpha$ in sector $s$.
Since the colors are grouped differently in
different sectors, their odd-cycle expectations
can differ even when the internal states are
identical. Such a preparation is also preserved
by the exchange dynamics of our first model.

We emphasize that, away from uniform preparation,
exchange operators with identical characters need
not give identical expectation values.
For example, $R_{\rm tw}=(X\otimes X)P$,
where $X$ is the Pauli bit-flip operator,
is equivalent to ordinary bosonic exchange
under a transformation on alternating particle
positions. Nevertheless, for
$\sigma=\operatorname{diag}(0.8,0.2)$,
the ordinary three-cycle expectation is $0.52$,
whereas the transformed exchange gives $0.16$.
The common internal preparation is generally
not preserved by the transformed exchange
Hamiltonian.

Similarly, correlations between particles can
produce odd-cycle contrast under ordinary exchange.
For instance, the state
$(\ket{212}+\ket{221})/\sqrt2$ gives a three-cycle
expectation of $1/2$ when both colors are bosonic,
and $-1/2$ when color 2 is fermionic.
The above distinction therefore relies on
independent internal preparation and the ordinary
exchange rules defined in the main text.

\subsection{Effects of imperfect internal preparation}
\label{app:preperrors}

For uniformly populated colors, ordinary exchange
gives $c_3=1/m^2$. It is therefore useful to
consider the quantity
\begin{equation}
W_3=m^2c_3-1
=\frac1m\sum_\alpha(g_\alpha^3-g_\alpha).
\label{eq:witness}
\end{equation}
Every group containing more than one color
contributes positively to $W_3$.
Thus, $W_3=0$ precisely for ordinary exchange
characters \cite{lechner}, while the smallest
positive value for $m\geq2$ is $6/m$.
For the five-color sectors in
Fig.~\ref{fig:exchange_rules}(b), we obtain
$W_3=1.2,2.4,4.8$.

To understand the effect of imperfect preparation,
let us consider an ordinary internal state
$\rho_c$ compatible with the exchange rules,
with eigenvalues $1/m+\delta_i$.
Using $c_3=\tr\rho_c^3$, we obtain
\begin{equation}
W_3^{\rm ord}
=3m\sum_i\delta_i^2+m^2\sum_i\delta_i^3.
\end{equation}
Since $\sum_i\delta_i=0$, the linear contribution
vanishes. The three-cycle expectation of ordinary
exchange is therefore insensitive to small
preparation errors at linear order.

More quantitatively, for a trace distance
$\epsilon=\frac12\sum_i|\delta_i|\leq1/m$
from the uniform state, convexity of the cubic
function gives
\begin{equation}
0\leq W_3^{\rm ord}\leq6m\epsilon^2.
\label{eq:robust}
\end{equation}
For example, at $m=5$, a preparation error of
$\epsilon\leq0.1$ gives $W_3^{\rm ord}\leq0.3$,
considerably smaller than the ideal values
obtained for our generalized sectors.
Sector-dependent internal preparations can
nevertheless produce odd-cycle contrast even
for ordinary exchange.

Interestingly, the masking of lower-order
exchange responses in our generalized sectors
is more sensitive to internal preparation.
Consider two sectors with identical pair-exchange
expectations under uniform preparation.
For a common internal state
$\rho_c=\id/m+\delta\rho$, the difference in
the expectation of the pair-exchange projector
$P_2$ is
\begin{equation}
\delta P_2
=\frac1m\tr[(D_A-D_B)\delta\rho]
+O(\epsilon^2),
\end{equation}
where $D_s=\tr_2R_s=\tr_1R_s$ and
$\epsilon=\|\delta\rho\|_1/2$.
Unlike the ordinary three-cycle expectation,
the linear contribution need not vanish.
Small deviations from uniform color populations
can therefore reveal temporal order in pair
exchange even when it is ideally masked.

Observing the precise hierarchy of responding
energy cumulants thus requires control over
the internal preparation.
In an encoded simulator, uniform internal states
can be restored by independently randomizing
the colors over the entire internal space of
each particle, without changing its statistical
sector. We employ this procedure at readout
in our thermal model to recover the exchange
hierarchy without modifying the collective
population dynamics.

\section{Quantum simulation and experimental readout}
\label{app:circuit}

\subsection{Encoding statistical sectors and particle exchange}
\label{app:encoding}

The separation between collective population
dynamics and particle exchange suggests a possible
realization on programmable quantum platforms.
Each particle can be represented by two quantum
registers, encoding its statistical sector and
internal color, respectively.

For particles occupying the same sector, the
exchange operation is determined by the groups
to which their colors belong. It either leaves
the colors unchanged with the prescribed sign
or interchanges them according to the exchange
rules defined in the main text. For particles
occupying different sectors, both the sector
and color labels are interchanged. These
operations can be implemented coherently.

The conversion pulse, on the other hand, acts
only on the sector registers. It can be
implemented by independently applying cyclic
shifts with the probabilities in
Eq.~\eqref{eq:kick}, together with dephasing
in the sector basis.
Although both registers are accessible in such
an implementation, our exchange measurements
do not require direct measurement of either.

\begin{figure*}[!t]
\centering
\includegraphics[width=.78\textwidth]
{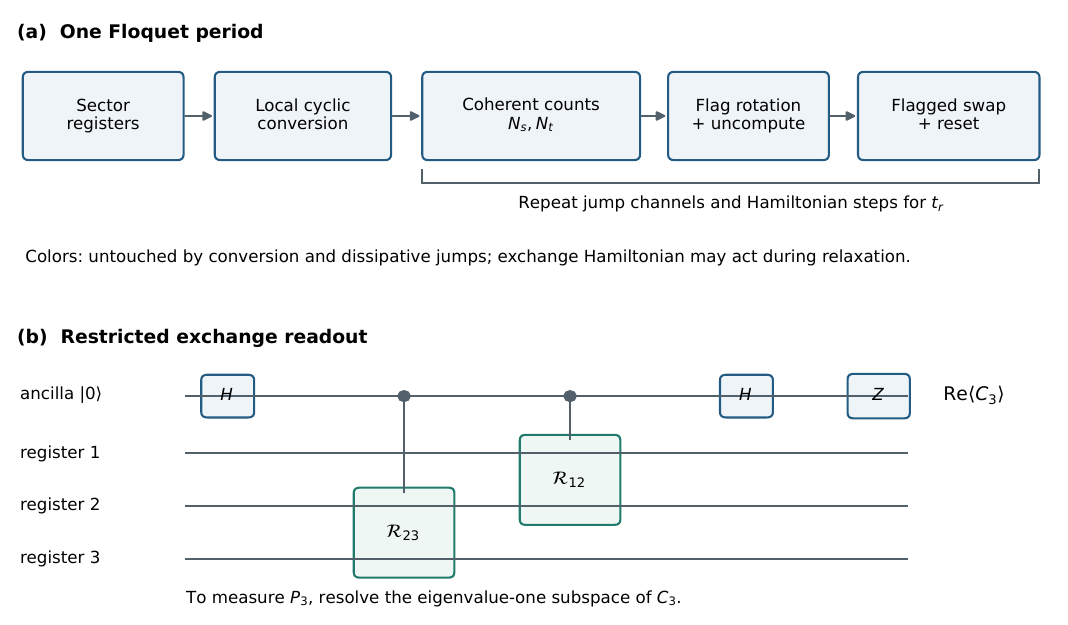}
\caption{
Register implementation of the Floquet protocol
and exchange measurements.
(a) Conversion followed by collective relaxation
and Hamiltonian evolution. The occupation registers
are coherently uncomputed before the conditional
conversion.
(b) Interferometric measurement of the cyclic
exchange $C_3=\mathcal R_{12}\mathcal R_{23}$,
with the rightmost operator acting first.
The projector $P_3$ can be measured using a
three-level ancillary register.
The circuits illustrate the logical operations
independently of the hardware geometry.
}
\label{fig:circuit}
\end{figure*}

\subsection{Engineering relaxation through quantum collisions}
\label{app:collisions}

Unlike the conversion pulse, the collective
relaxation requires dissipative transitions
whose rates depend on the instantaneous sector
populations. A possible realization is provided
by quantum collision models
\cite{ciccarello2022,cattaneo2021,cattaneo2023},
where auxiliary qubits are repeatedly coupled
to the system and reset after each interaction.

For a dissipative jump operator $L$, we consider
the system--ancilla interaction
\begin{align}
U_L\ket{\psi}\ket{0}_a
={}&\sqrt{\id-hL^\dagger L}
\ket{\psi}\ket{0}_a\nonumber\\
&+\sqrt{h}L\ket{\psi}\ket{1}_a,
\end{align}
where $hL^\dagger L\leq\id$.
For the jump operators in our first model,
$h\gamma\leq1$ is sufficient.
Tracing out the ancilla gives the channel
\begin{align}
\mathcal E_L(\rho)
={}&\sqrt{\id-hL^\dagger L}\,
\rho\sqrt{\id-hL^\dagger L}\nonumber\\
&+hL\rho L^\dagger\\
={}&\rho+h\D[L]\rho+O(h^2).
\end{align}
The desired dissipative dynamics is recovered
by repeating these interactions in the limit
$h\to0$.

To implement the population-dependent jumps in
Eq.~\eqref{eq:L}, we first compute the occupations
$N_s$ and $N_t$ using auxiliary registers.
For a particle occupying sector $t$, the
ancilla is rotated such that the probability
of occupying $\ket{1}_a$ is
\begin{equation}
\frac{h\gamma}{N}[n_s-n_t+1]_+,
\end{equation}
and is zero otherwise.
The occupation registers are then uncomputed,
and the conversion from sector $t$ to sector $s$
is performed conditionally on the ancilla,
as illustrated in Fig.~\ref{fig:circuit}(a).

In this way, the instantaneous population
difference controls the probability of a
dissipative transition. Importantly, the
occupations are computed coherently rather
than measured, thereby avoiding additional
dephasing. Repeating this procedure for all
jump operators, interspersed with evolution
under $H_0$, generates the relaxation dynamics
of our first model.

For fixed $q$, a direct implementation requires
an estimated $O(N^2\log N)$ reversible operations
per time step, excluding Hamiltonian evolution
and precision-dependent gate synthesis.
Thus, although the individual transitions act
on single particles, their implementation
retains the collective nature of the relaxation.

In our thermal model, the individual particle
conversions are replaced by conditional Gibbs
updates of entire trimers. These updates can
be implemented by measuring the sector
occupations outside a trimer and replacing
its state with the corresponding conditional
Gibbs state. Although each update acts on only
three particles, the thermal relaxation remains
collective through its dependence on the
exterior occupations.

These constructions provide possible quantum
simulations of our relaxation mechanisms,
rather than experimentally benchmarked
implementations.

\subsection{Measuring exchange observables and energy fluctuations}
\label{app:readout}

A cyclic exchange can be measured by preparing
an ancillary qubit in the state
$(\ket{0}_a+\ket{1}_a)/\sqrt{2}$ and applying
a controlled exchange operation $C_k$.
Measuring the ancilla in the basis
$\ket{\pm}_a=(\ket{0}_a\pm\ket{1}_a)/\sqrt{2}$
gives the probabilities
\begin{equation}
p_\pm=\frac12
\left(1\pm\operatorname{Re}\langle C_k\rangle\right).
\end{equation}
The difference between these probabilities
gives the real part of the cycle expectation
\cite{ekert,brun}, which is real for the
ensembles considered in the main text.

Since cyclic exchanges can be constructed
from successive pair exchanges, this procedure
does not require a direct multiparticle
exchange interaction.
For instance, $C_3$ can be implemented by
successively applying the controlled operations
$\mathcal R_{23}$ and $\mathcal R_{12}$,
as shown in Fig.~\ref{fig:circuit}(b).
Similarly, the projector $P_3$ can be measured
using a three-level ancilla initialized in
$\sum_{j=0}^2\ket{j}_a/\sqrt{3}$.
Applying the controlled operations $C_3^j$,
followed by an inverse Fourier transform on
the ancilla, gives outcome zero with
probability $\langle P_3\rangle$.

To probe the hierarchy of energy cumulants,
however, we must measure the fluctuations
of the entire exchange energy rather than
those of individual bonds, since neighboring
exchange operators do not generally commute.

A possible approach is to let the exchange
energy generate a relative phase between
the two states of an ancillary qubit
\cite{dorner2013,mazzola2013}.
With conversion and relaxation suspended,
we implement controlled evolution under
$H_{\rm ex}^{(N_c)}$ for a probe time $\tau$.
Measurements of the two transverse components
of the ancilla give the real and imaginary
parts of the characteristic function
\begin{equation}
\mathcal G(\tau)
=\tr\left[\rho\,e^{-i\tau H_{\rm ex}^{(N_c)}}\right],
\end{equation}
where $\rho$ is the reduced density matrix
of the probe cluster at the chosen
stroboscopic time, and $\hbar=1$.
The energy cumulants follow from
\begin{equation}
\kappa_r=i^r
\left.\frac{\partial^r}{\partial\tau^r}
\ln\mathcal G(\tau)\right|_{\tau=0}.
\end{equation}

By repeating this measurement at different
stroboscopic times, we can determine which
energy cumulants exhibit subharmonic
oscillations without directly measuring
the sector or color labels.
In our thermal model, the hierarchy of
exchange responses can be recovered by
independently randomizing the internal
colors of the probe particles before
measurement.
Accessing progressively higher cumulants,
however, requires increasingly accurate
measurements of the characteristic function.

\section{Thermodynamics of exchange clusters}
\label{app:thermo}

We now examine how higher-order exchange processes
influence the thermodynamics of interacting particles.
In particular, we show how exchange statistics can
favor certain configurations of sector occupations
without lifting the thermodynamic degeneracy between
the statistical sectors.

\subsection{Thermodynamic equivalence of statistical sectors}

Let us consider a cluster of $\ell$ particles with
exchange Hamiltonian
\begin{equation}
H_{\rm ex}^{(\ell)}
=-\sum_{i<j}g_{ij}\R_{ij},
\end{equation}
where the couplings $g_{ij}$ can be chosen independently.
Since products of pair-exchange operators generate
permutations, the moments of the Hamiltonian within
a homogeneous statistical sector $s$ take the form
\begin{equation}
\frac{1}{m^\ell}
\tr_s[(H_{\rm ex}^{(\ell)})^r]
=\sum_{\pi\in S_\ell}h_{r,\pi}
\prod_{a=1}^{n_\pi}c_{k_a,s},
\end{equation}
where $k_a$ is the length of the $a$th disjoint
cycle of the permutation $\pi$, with $c_{1,s}=1$.
The coefficients $h_{r,\pi}$ depend on the exchange
couplings but not on the statistical sector.

Since every cycle contains at most $\ell$ particles,
all moments of the Hamiltonian are identical in
the different sectors for $\ell<k_*$.
For sectors with the same internal dimension,
this implies identical energy spectra, including
their degeneracies, and hence
\begin{equation}
\mathcal Z_{\ell,s}(\beta)
=\mathcal Z_{\ell,t}(\beta),
\qquad \ell<k_*,
\end{equation}
for arbitrary temperatures and exchange couplings.

Let us now allow the particles to occupy different
statistical sectors. For a particular assignment
$\bm s=(s_1,\ldots,s_\ell)$, the normalized
statistical weight is
\begin{equation}
w(\bm s)=\frac{1}{m^\ell}
\tr\left[\Pi_{\bm s}
e^{-\beta H_{\rm ex}^{(\ell)}}\right],
\label{eq:clusterweight}
\end{equation}
where $\Pi_{\bm s}$ projects onto the corresponding
sector configuration.

A permutation contributes to this trace only when
the particles belonging to each of its disjoint
cycles occupy the same statistical sector.
More explicitly,
\begin{equation}
\frac{1}{m^\ell}\tr[\Pi_{\bm s}\R_\pi]
=\prod_{a=1}^{n_\pi}
\left[
c_{k_a,s_{i_a}}
\prod_{i\in\mathcal C_a}\delta_{s_i,s_{i_a}}
\right],
\end{equation}
where $\mathcal C_a$ denotes the particles belonging
to the $a$th cycle and $i_a$ is any particle
within that cycle.

For $\ell<k_*$, the cycle expectations are
independent of the sector. The statistical weight
therefore depends on which particles occupy the
same sector, but not on the identities of those
sectors. Exchange interactions can thus favor
alignment of the sector occupations while
preserving the symmetry between the sectors.

\subsection{Partition function of interacting trimers}
\label{app:trimer}

To understand how this tendency towards alignment
depends on the exchange statistics, let us first
consider a dimer with Hamiltonian
$H_{\rm ex}^{(2)}=-g\R_{12}$.
Using $\R_{12}^2=\id$, the normalized partition
function for two particles occupying the same
sector is
\begin{equation}
z_2(K)=\cosh K+c_2\sinh K,
\label{eq:dimerpartitionSM}
\end{equation}
where $K=\beta g$.
Thus, matching the pair-exchange expectation is
sufficient to reproduce the normalized dimer
thermodynamics.

The situation changes for a trimer with Hamiltonian
$H_{\rm ex}^{(3)}=-gX$, where
$X=\R_{12}+\R_{23}$.
Using the exchange relations, we obtain
\begin{equation}
\begin{aligned}
X^2&=2\id+C_3+C_3^\dagger,\\
X^3&=3X+2\R_{13},\\
X^4&=5X^2-4\id,
\end{aligned}
\end{equation}
where $C_3=\R_{12}\R_{23}$.
The last identity restricts the eigenvalues of
$X$ to $\{-2,-1,1,2\}$, allowing us to express
the Boltzmann operator as
\begin{align}
e^{KX}={}&a_0\id
+b_1(\R_{12}+\R_{23})
+b_2\R_{13}\nonumber\\
&+b_3(C_3+C_3^\dagger),
\label{eq:trimerexpansion}
\end{align}
with
\begin{equation}
\begin{aligned}
a_0&=\frac{\cosh(2K)+2\cosh K}{3},\\
b_1&=\frac{\sinh(2K)+\sinh K}{3},\\
b_2&=\frac{\sinh(2K)-2\sinh K}{3},\\
b_3&=\frac{\cosh(2K)-\cosh K}{3}.
\end{aligned}
\end{equation}

Taking the normalized trace for a homogeneous
trimer gives
\begin{align}
z_3(K)
&=a_0+(2b_1+b_2)c_2+2b_3c_3\nonumber\\
&=a_0+c_2\sinh(2K)\nonumber\\
&\quad+\frac{2c_3}{3}
[\cosh(2K)-\cosh K].
\label{eq:trimerpartitionSM}
\end{align}
Unlike the dimer, the trimer is sensitive to
three-particle exchange even though its Hamiltonian
contains only pairwise interactions.
Furthermore, since $\cosh(2K)-\cosh K>0$
for $K\ne0$, increasing the three-cycle expectation
at fixed $c_2$ enhances the statistical weight
of a homogeneous trimer for either sign of the
exchange coupling.

To understand the resulting interaction between
sector occupations, we now allow the three particles
to occupy different sectors.
Using Eq.~\eqref{eq:trimerexpansion}, we obtain
\begin{align}
w(s_1,s_2,s_3)
={}&a_0+c_2b_1(\delta_{s_1,s_2}
+\delta_{s_2,s_3})\nonumber\\
&+c_2b_2\delta_{s_1,s_3}\nonumber\\
&+2b_3c_3\delta_{s_1,s_2}\delta_{s_2,s_3},
\label{eq:trimerconfig}
\end{align}
where we have assumed that the statistical sectors
share the same pair and three-cycle expectations.

Introducing
\begin{equation}
\begin{aligned}
a_2&=c_2\sinh(2K),\\
a_3&=\frac{2c_3}{3}[\cosh(2K)-\cosh K],
\end{aligned}
\end{equation}
and summing over the different arrangements of
each sector composition, we obtain
\begin{equation}
\begin{aligned}
W_{AAA}&=A=a_0+a_2+a_3,\\
W_{AAB}&=B=3a_0+a_2,\\
W_{ABC}&=6a_0,
\end{aligned}
\label{eq:trimerweights}
\end{equation}
where $A$, $B$, and $C$ in the composition
subscripts denote distinct statistical sectors.

We thus find that while pair exchange contributes
whenever two particles occupy the same sector,
the three-cycle contribution survives only when
all three particles occupy the same sector.
Increasing $c_3$ therefore favors homogeneous
trimers without favoring any particular sector.

\subsection{Effective interactions between sector occupations}

After tracing out the internal colors, the above
statistical weights suggest a simple classical
description of the sector occupations.
Although different arrangements of the same
composition can have different weights, the
collective field in our thermal model depends
only on the sector occupations.
It is therefore sufficient to consider the
arrangement-averaged weights $A$, $B/3$, and
$a_0$ for the three possible compositions.

These weights can be expressed in terms of
an effective three-site Potts interaction \cite{wupotts,wustanley},
\begin{align}
\overline w(s_1,s_2,s_3)
=a_0\exp\bigg[
&\lambda_2\sum_{i<j}\delta_{s_i,s_j}\nonumber\\
&+\lambda_3\delta_{s_1,s_2}\delta_{s_2,s_3}
\bigg],
\end{align}
where
\begin{equation}
\begin{aligned}
\lambda_2&=\ln\frac{B}{3a_0},\\
\lambda_3&=\ln\frac{27a_0^2A}{B^3}.
\end{aligned}
\label{eq:effectivepotts}
\end{equation}

Interestingly, the effective pair interaction
depends only on the pair-exchange expectation,
whereas the three-particle interaction also
depends on the three-cycle expectation.
In Table~\ref{tab:effectivecouplings}, we compare
these interactions for the eighteen-color family
considered in the main text and the three ordinary
systems having the same pair-exchange expectation.

\begin{table}[h]
\caption{Effective dimensionless interactions
between sector occupations at $K=3$.
All four systems have $c_2=1/18$.}
\label{tab:effectivecouplings}
\begin{ruledtabular}
\begin{tabular}{lcc}
Statistics & $\lambda_2$ & $\lambda_3$\\
Generalized, $m=18$ & $0.0493$ & $0.108$\\
Ordinary, $m=6$ & $0.0493$ & $0.034$\\
Ordinary, $m=12$ & $0.0493$ & $0.004$\\
Ordinary, $m=18$ & $0.0493$ & $-0.002$\\
\end{tabular}
\end{ruledtabular}
\end{table}

Although the effective pair interaction is
identical in all four systems, generalized
exchange produces a considerably stronger
three-particle interaction.
The resulting enhancement of the tendency
towards alignment will play an important role
in stabilizing temporal order in our thermal
model.

These composition weights could also be
reproduced at fixed temperature in an ordinary
system by introducing an explicit three-particle
interaction between the sector occupations.
The interesting feature of generalized exchange
is that such an interaction emerges naturally
from a Hamiltonian containing only pairwise
exchange interactions.

\section{Thermal relaxation and mean-field dynamics}
\label{app:thermalrelaxation}

Having established the enhanced tendency towards
alignment arising from generalized exchange, we now
examine how this enters the relaxation dynamics of
our thermal Floquet model.

\subsection{Conditional thermal relaxation}
\label{app:conditionalthermal}

Since exchange interactions conserve the sector
occupations of each trimer, the particles outside
a given trimer $\mathcal C$ act as an effective
field on the particles within it.
For exterior occupations $\bm n=(n_0,\ldots,n_{q-1})$,
the conditional Hamiltonian is
\begin{equation}
H_{\mathcal C}(\bm n)
=H_{{\rm ex},\mathcal C}
-\frac{J}{2N}\sum_s
(n_s+N_{\mathcal C,s})^2.
\end{equation}
Our relaxation mechanism replaces the state of
each trimer, at a rate $\nu$, with its conditional
Gibbs state
\begin{equation}
\rho_{\mathcal C}^{\rm th}(\bm n)
=\frac{e^{-\beta H_{\mathcal C}(\bm n)}}
{\tr_{\mathcal C}e^{-\beta H_{\mathcal C}(\bm n)}}.
\end{equation}
Each update thus allows the particles within a
trimer to redistribute themselves among the
statistical sectors according to their exchange
energies and the collective field.

Denoting the projector onto the exterior occupations
by $Q_{\overline{\mathcal C},\bm n}$, the corresponding
thermal update is
\begin{align}
\mathcal T_{\mathcal C}(\rho)
=\sum_{\bm n}
&\rho_{\mathcal C}^{\rm th}(\bm n)
\otimes\nonumber\\
&\tr_{\mathcal C}\left[
Q_{\overline{\mathcal C},\bm n}
\rho
Q_{\overline{\mathcal C},\bm n}
\right].
\label{eq:thermalresetSM}
\end{align}
This update preserves the exterior state within
each occupation subspace, while removing coherences
between different exterior occupations.

Let $\ket{a;\bm n}$ and $E_a(\bm n)$ denote the
eigenstates and energies of $H_{\mathcal C}(\bm n)$.
The corresponding Lindblad operators are
\begin{align}
L_{\mathcal C,\bm n}^{ab}
={}&\sqrt{\nu q_a(\bm n)}
\ket{a;\bm n}\bra{b;\bm n}
\nonumber\\
&\otimes Q_{\overline{\mathcal C},\bm n},
\label{eq:thermaljumps}
\end{align}
where $q_a(\bm n)=e^{-\beta E_a(\bm n)}/\sum_b e^{-\beta E_b(\bm n)}$ is the conditional Boltzmann probability. These operators satisfy
\begin{equation}
\sum_{\bm n,a,b}
\mathcal D[L_{\mathcal C,\bm n}^{ab}]\rho
=\nu[\mathcal T_{\mathcal C}(\rho)-\rho],
\end{equation}
thereby reproducing the dissipative generator
introduced in the main text.

Although each update acts on only three particles,
the state prepared depends on the occupations
of all remaining particles. The relaxation thus
constitutes an engineered thermal reservoir with
collective feedback.

In the absence of periodic conversion, this
relaxation preserves the Gibbs state
$\rho_\beta\propto e^{-\beta H_{\rm th}}$.
Indeed, since the Hamiltonian separates into
trimer and exterior contributions at fixed
exterior occupations, we can write
\begin{equation}
\rho_\beta
=\sum_{\bm n}P_\beta(\bm n)
\rho_{\mathcal C}^{\rm th}(\bm n)
\otimes
\rho_{\overline{\mathcal C}}^\beta(\bm n),
\label{eq:gibbsdecomposition}
\end{equation}
where $P_\beta(\bm n)$ is the equilibrium
probability of the exterior occupations.
It follows immediately that
$\mathcal T_{\mathcal C}(\rho_\beta)=\rho_\beta$
for every trimer.

Furthermore, the transition rates
$W_{a\leftarrow b}(\bm n)=\nu q_a(\bm n)$
satisfy detailed balance,
\begin{equation}
\frac{W_{a\leftarrow b}(\bm n)}
{W_{b\leftarrow a}(\bm n)}
=e^{-\beta[E_a(\bm n)-E_b(\bm n)]}.
\end{equation}
More generally, the adjoint thermal update is
a Gibbs-weighted conditional expectation onto
the exterior observables that are block-diagonal
in the exterior occupations. The dissipative
generator therefore satisfies quantum detailed
balance with respect to $\rho_\beta$.

\subsection{Mean-field population dynamics}
\label{app:thermalMF}

In the thermodynamic limit, the collective field
experienced by each trimer is determined by the
macroscopic sector populations $p_s$.
Neglecting corrections of order $1/N$ in the
conditional Hamiltonian gives
\begin{equation}
h_{\rm th}(\bm p)
=H_{{\rm ex},\mathcal C}
-J\sum_s p_sN_{\mathcal C,s}.
\end{equation}

Since each of the $N/3$ trimers is independently
updated at rate $\nu$, the population dynamics
takes the simple form
\begin{equation}
\dot p_s=\nu[P_s^{\rm eq}(\bm p)-p_s],
\label{eq:thermalMFSM}
\end{equation}
where $P_s^{\rm eq}(\bm p)$ is the equilibrium
fraction of particles occupying sector $s$
within a trimer subject to the collective field.

Introducing $j=\beta J$, $u_s=e^{jp_s}$, and
$Y_k=\sum_s u_s^k$, the collective field modifies
the weight of a trimer configuration by a factor
$u_{s_1}u_{s_2}u_{s_3}$.
Using the configuration weights derived in
Appendix~\ref{app:trimer}, we obtain
\begin{align}
z_{\rm th}(\bm p)
&=\sum_{s_1,s_2,s_3}
w(s_1,s_2,s_3)u_{s_1}u_{s_2}u_{s_3}
\nonumber\\
&=a_0Y_1^3+a_2Y_1Y_2+a_3Y_3,
\label{eq:thermalZSM}
\end{align}
with the coefficients $a_0$, $a_2$, and $a_3$
defined in Appendix~\ref{app:trimer}.
The equilibrium occupations follow from
\begin{equation}
P_s^{\rm eq}(\bm p)
=\frac{1}{3j}
\frac{\partial\ln z_{\rm th}}{\partial p_s}.
\end{equation}

Unlike in our first model, the population
dynamics now depends explicitly on the exchange
statistics. Even when the pair-exchange
expectations are identical, the three-cycle
contribution changes the equilibrium populations
towards which the system relaxes.

\subsection{Relaxation potential and stability of the disordered state}
\label{app:thermalpotential}

The population dynamics can be understood in
terms of the relaxation potential
\begin{equation}
\Phi(\bm p)
=\frac{3j}{2}\sum_s p_s^2
-\ln z_{\rm th}(\bm p).
\end{equation}
Indeed, Eq.~\eqref{eq:thermalMFSM} takes the form
\begin{equation}
\dot p_s=-\frac{\nu}{3j}
\frac{\partial\Phi}{\partial p_s}.
\label{eq:thermalgradient}
\end{equation}
Consequently, for $j>0$,
\begin{equation}
\frac{d\Phi}{dt}
=-\frac{\nu}{3j}
\sum_s\left(
\frac{\partial\Phi}{\partial p_s}
\right)^2\leq0.
\end{equation}

Depending on the parameters, the mean-field
potential $\Phi$ can possess both ordered and
disordered minima. The barrier separating
these minima provides an equilibrium reference
scale for the lifetime of temporal order,
although the actual escape process occurs in
a periodically driven system.

To examine the stability of the disordered
configuration, we consider small deviations
$p_s=1/q+\delta p_s$, with $\sum_s\delta p_s=0$.
The response of the equilibrium occupations
to the collective field is determined by the
occupation fluctuations within a trimer,
\begin{equation}
\frac{\partial P_s^{\rm eq}}{\partial p_t}
=\frac{j}{3}
\mathrm{Cov}(N_{\mathcal C,s},N_{\mathcal C,t}).
\end{equation}
By symmetry, all polarization perturbations
about the disordered configuration evolve
as $\delta\dot p_s=\Lambda\delta p_s$, where
\begin{align}
\Lambda=\nu\bigg[
\frac{j}{3}\big(
&\mathrm{Var}(N_{\mathcal C,s})\nonumber\\
&-\mathrm{Cov}(N_{\mathcal C,s},
N_{\mathcal C,t})
\big)-1
\bigg],
\label{eq:thermalgrowth}
\end{align}
with $s\ne t$.

For the three-sector model, evaluating these
fluctuations using the composition weights
of Appendix~\ref{app:trimer} gives
\begin{equation}
\Lambda=\nu\left[
j\frac{3A+2B}{3A+6B+6a_0}-1
\right].
\label{eq:thermalgrowthtrimer}
\end{equation}

The conversion pulse reduces the polarization
by a factor $r=1-qe/(q-1)$, while relaxation
changes small deviations from the disordered
state by a factor $e^{\Lambda t_r}$.
The corresponding Floquet multiplier is
therefore
\begin{equation}
\mu_{\rm dis}=r e^{\Lambda t_r}.
\label{eq:thermaldisorderedmultiplier}
\end{equation}
For $\Lambda>0$ and $r>0$, the disordered state
loses stability at
\begin{equation}
e_{\rm lin}
=\frac{q-1}{q}
\left(1-e^{-\Lambda t_r}\right).
\label{eq:thermallinearboundary}
\end{equation}

Interestingly, this expression has the same
form as the phase boundary of our first model,
with $G$ replaced by $\Lambda t_r$.
The relaxation growth rate, however, now
depends on the exchange statistics.

Furthermore, the disordered configuration
can remain stable even when relaxation is
sufficiently strong to sustain an ordered
configuration. This coexistence of ordered
and disordered solutions gives rise to the
bistability observed in our thermal model.

\section{Stability and exchange signatures of thermal temporal order}
\label{app:thermalstability}

We now examine the robustness of temporal order
in our thermal model, the role of fluctuations
at finite system sizes, and the influence of
thermal relaxation on its exchange signatures.

\subsection{Stability of the ordered orbit}
\label{app:thermalorbit}

Let us first consider the mean-field dynamics
of the three-sector model, starting from a
configuration with one dominant sector and
equally populated minority sectors,
\begin{equation}
\bm p=
\left(
\frac{1+2M}{3},
\frac{1-M}{3},
\frac{1-M}{3}
\right).
\end{equation}
The symmetry between the minority sectors is
preserved by the mean-field dynamics in the
rotating frame. We can therefore construct
the one-period map
$M_{n+1}=\mathcal F_{\rm th}(M_n)$
by applying the conversion pulse, $M_n\to rM_n$,
followed by thermal relaxation for a duration
$t_r$.

For the parameters considered in
Fig.~\ref{fig:thermalclock},
$K=3$, $j=2.615$, $\nu t_r=30$, and $e=0.025$,
the generalized system exhibits three fixed
points,
\begin{equation}
M=0,\qquad M_{\rm u}\simeq0.2211,
\qquad M_*\simeq0.5509.
\end{equation}
The intermediate fixed point separates the
ordered and disordered basins along the
symmetric population line.
Physically, relaxation can restore the
polarization lost during conversion only
when the initial polarization is sufficiently
large.

To examine the stability against more general
population perturbations, we numerically
calculate the Floquet multipliers along and
transverse to the symmetric population line.
For the ordered orbit, we obtain
$\mu_\parallel\simeq0.031$ and
$\mu_\perp\simeq1.7\times10^{-8}$,
confirming its stability in both directions.
The intermediate solution is unstable along
the symmetric line, with multipliers
$4.37$ and $1.8\times10^{-4}$, while the
disordered solution is stable in both
directions, with multipliers $0.101$.

In contrast, the polarization maps of the
three ordinary systems with identical
pair-exchange expectations lie below the
diagonal for positive $M$ at these parameters.
Their polarization therefore decays even
from a fully polarized configuration.

At $K=3$, the ordered solution on the symmetric
population line first appears at $j\simeq2.5674$
for generalized exchange, compared with
$2.6251$, $2.6489$, and $2.6534$ for ordinary
exchange with $m=6$, $12$, and $18$, respectively.
The enhanced three-cycle contribution thus
reduces the collective interaction required
to sustain temporal order.

\begin{figure*}[t]
\centering
\includegraphics[width=0.95\textwidth]
{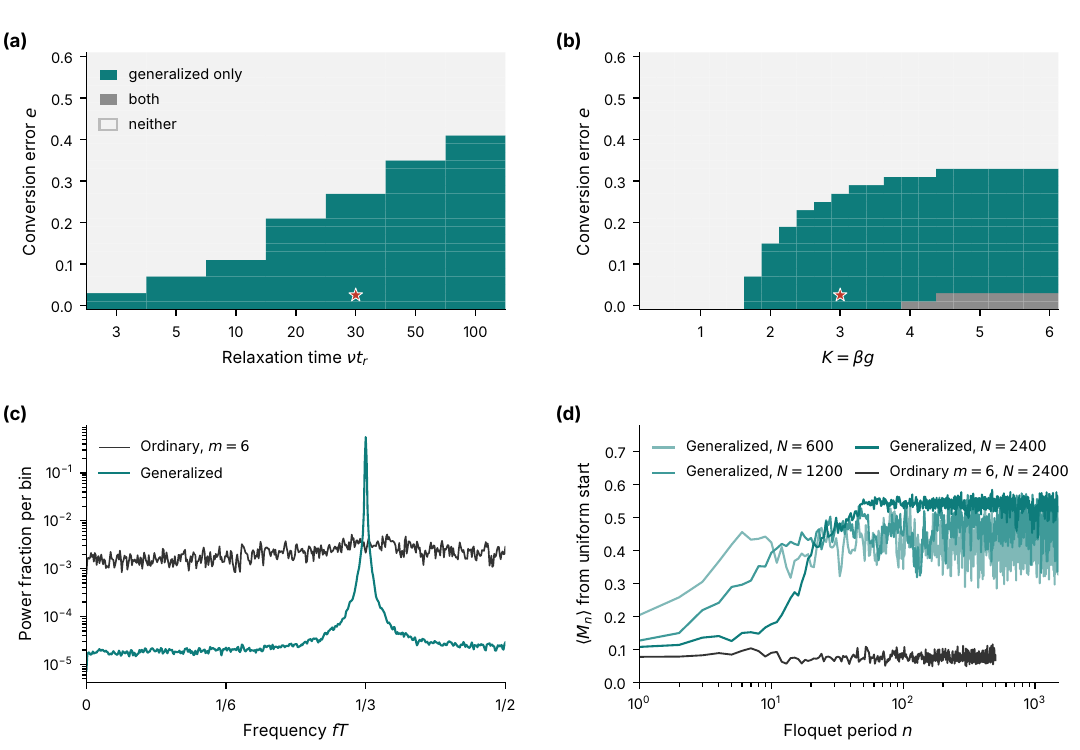}
\caption{
Robustness and finite-size properties of
thermal temporal order.
(a) Stability against conversion errors for
different relaxation durations, at $K=3$
and $j=2.615$.
(b) Stability against conversion errors for
different exchange strengths, at $j=2.615$
and $\nu t_r=30$.
The colored regions indicate whether temporal
order is sustained from a fully polarized
configuration by the generalized system only,
by both the generalized and ordinary $m=6$
systems, or by neither system.
The stars indicate the parameters used in
Fig.~\ref{fig:thermalclock}.
(c) Power spectra of the stroboscopic order
parameter for the generalized and ordinary
$m=6$ systems at $N=2400$.
(d) Ensemble-averaged magnitude of the order
parameter starting from uniformly populated
sectors, for different system sizes.
The parameters in (c) and (d) are those of
Fig.~\ref{fig:thermalclock}.
}
\label{fig:thermalsupplement}
\end{figure*}

Figures~\ref{fig:thermalsupplement}(a) and (b)
illustrate the robustness of temporal order
against conversion errors.
Here, we compare the generalized system with
the ordinary six-color system, which has the
largest three-cycle expectation among the
ordinary systems considered.

Increasing the relaxation duration allows
the system to recover more of the polarization
lost during conversion, thereby improving its
tolerance to conversion errors.
Interestingly, sufficiently strong exchange
interactions can also stabilize temporal
order in the ordinary system.
The role of generalized exchange is therefore
not to prohibit temporal order under ordinary
statistics, but to sustain it under conditions
where the corresponding ordinary systems
relax towards disorder.

\subsection{Finite-size fluctuations and spontaneous polarization}
\label{app:thermalfluctuations}

At finite system sizes, fluctuations arising
from the stochastic thermal updates can play
two competing roles: they can destroy an
initially ordered configuration, but can
also generate polarization starting from
disorder.

To examine the decay of temporal order, we
initialize the particles independently with
sector probabilities
$\bm p_0=(0.701,0.1495,0.1495)$,
corresponding approximately to the ordered
mean-field configuration of the generalized
system.
We define the lifetime as the first stroboscopic
time at which the initially dominant sector
ceases to be the most populated sector in
the rotating frame.
This measures the loss of memory of the
initial temporal phase, rather than the
disappearance of polarization altogether.

For the generalized system, fitting the
lifetimes in Fig.~\ref{fig:thermalstability}(b)
to $\tau/T\propto e^{\alpha N}$ gives
$\alpha=0.0028\pm0.0003$, comparable to the
equilibrium reference value
$\Delta\Phi/3\simeq0.00298$.
This proximity is consistent with the long
relaxation duration used here: the
stroboscopic polarization $M_*\simeq0.5509$
is already very close to its equilibrium
value $M_{\rm eq}\simeq0.5515$.

In contrast, the ordinary systems lose their
initial temporal phase within approximately
three to six driving periods over the range
of system sizes considered.
While the generalized system must fluctuate
out of an ordered basin, the ordinary systems
already relax towards disorder at the
mean-field level.

The persistence of temporal order is also
reflected in the slowly decaying autocorrelation
function of Fig.~\ref{fig:thermalstability}(c).
For $N=2400$, its characteristic decay time
of approximately $1350$ periods is consistent
with the independently obtained mean lifetime
of approximately $1115$ periods.
The corresponding frequency spectrum exhibits
a pronounced subharmonic peak at $fT=1/3$,
in contrast to the broad spectrum of the
ordinary system
[Fig.~\ref{fig:thermalsupplement}(c)].

Interestingly, fluctuations can also facilitate
the formation of temporal order.
Although the uniform configuration is stable
under the mean-field dynamics, finite-size
fluctuations can generate sufficient polarization
to carry the system into an ordered basin.

To investigate this possibility, we initialize
the particles with equal probabilities of
occupying each sector and monitor
$M_n=|Z(nT)|$.
As shown in Fig.~\ref{fig:thermalsupplement}(d),
all sixteen realizations of the generalized
system at each of the sizes $N=600$, $1200$,
and $2400$ develop an ordered configuration.
The corresponding median times for the
formation of order are approximately $4$,
$9$, and $18.5$ driving periods.

This behavior is consistent with the relaxation
potential, for which the ordered minimum lies
below the disordered minimum by approximately
$0.0065$ per trimer.
The equilibrium barrier for escaping the
disordered minimum is approximately $0.0008$
per particle, considerably smaller than the
barrier for escaping the ordered minimum.

Fluctuations can thus generate temporal order
on timescales much shorter than those required
to destroy it.
In contrast, the ordinary six-color system
remains weakly polarized throughout the
corresponding simulations.

\subsection{Exchange signatures of thermal temporal order}
\label{app:thermalprobes}

An interesting feature of our thermal model
is that the exchange interactions responsible
for stabilizing temporal order cannot themselves
distinguish its three temporal phases in
conditional equilibrium.
Since the sectors have identical pair and
three-cycle expectations, the exchange-energy
distributions of the stabilizing trimers are
identical in the three symmetry-related
conditional Gibbs configurations.

We therefore consider a separate exchange
probe consisting of $N_c=24$ particles with
Hamiltonian
\begin{equation}
H_p=-g_p\sum_{i=1}^{N_c-1}\R_{i,i+1}.
\end{equation}
The particles are sampled from distinct trimers
to avoid the internal correlations between
particles belonging to the same trimer in
the mean-field limit.

To examine the effect of thermal preparation,
we obtain the one-particle reduced states
from the conditional trimer Gibbs states
in the collective field corresponding to
each temporal phase.
Unlike in our first model, the resulting
internal populations are not uniform.
Consequently, even the first and second
energy cumulants exhibit subharmonic
oscillations
[Fig.~\ref{fig:thermalstability}(d)].

The original hierarchy can nevertheless be
recovered by independently randomizing the
internal states of the probe particles over
the entire color space of their respective
sectors, without changing their sector
occupations.
Along the mean-field orbit, the first two cumulants
then become stationary, while the third retains its period-tripled
response.

To examine whether this hierarchy survives
finite-size fluctuations, we evaluate the
randomized probe cumulants along 32 stochastic
population trajectories at $N=2400$.
The subharmonic Fourier amplitudes of the
first three cumulants, in units of $g_p^r$,
are $0.0022$, $0.0074$, and $0.153$,
respectively, compared with noise levels
of $0.0026$, $0.0087$, and approximately
$0.0067$.
Thus, while the first two cumulants exhibit
no resolved subharmonic signal, the third
exhibits a signal approximately twenty-three
times larger than its noise level.

Our thermal model therefore illustrates
two distinct roles of higher-order exchange:
three-particle exchange enhances the stability
of temporal order, while four-particle exchange
distinguishes its temporal phases following
independent internal-state randomization.

\section*{Numerical methods}

For our first model, the finite-size population
dynamics is obtained by constructing the transition
matrix $B_N$ for the independent conversion of
particles. In the rotating frame, the single-particle
transition probabilities are $P_{ss}=1-e$ and
$P_{st}=e/(q-1)$ for $s\ne t$.
The matrix element $(B_N)_{\bm n',\bm n}$ is given
by the coefficient of $\prod_s z_s^{n'_s}$ in
\[
\prod_t\left(\sum_s P_{st}z_s\right)^{n_t}.
\]
The relaxation generator is $Q=W/\gamma$, with
off-diagonal entries determined by the population-dependent
transition rates and diagonal entries fixed by
probability conservation.
The finite-size relaxation times are obtained from
the eigenvalues of the Floquet matrix $F=e^{GQ}B_N$.

For our thermal model, the mean-field dynamics
is obtained by numerically integrating
Eq.~\eqref{eq:thermalMFSM}, with the equilibrium
occupations given by
\begin{align}
P_s^{\rm eq}(\bm p)
=\frac{1}{3z_{\rm th}}\big[
&3a_0u_sY_1^2\nonumber\\
&+a_2(u_sY_2+2u_s^2Y_1)\nonumber\\
&+3a_3u_s^3
\big].
\label{eq:thermalPeqSM}
\end{align}
The ordered-state boundaries are determined from
the appearance of nonzero fixed points of the
polarization map along the symmetric population
line. The disordered-state instability follows
from Eq.~\eqref{eq:thermaldisorderedmultiplier}.
The stability of the ordered solutions is examined
by numerically linearizing the full population map.

At finite system sizes, the thermal relaxation
is simulated using the Gillespie algorithm \cite{gillespie}.
Since each thermal update replaces the state
of an entire trimer, it is sufficient to keep
track of the sector compositions of the trimers.
For exterior occupations $\bm n$, the probability
of preparing a trimer with composition $\bm k$
is proportional to
\begin{equation}
W_{\bm k}
\exp\left[\frac{j}{2N}
\sum_s(n_s+k_s)^2\right],
\end{equation}
where $W_{\bm k}$ denotes the composition weight
derived in Appendix~\ref{app:trimer}.
The lifetimes, temporal correlations, and
frequency spectra are obtained by averaging
over independent stochastic realizations.
Realizations that retain their initial temporal
phase at the simulation cutoff are accounted
for using a right-censored exponential
lifetime estimator.

The exchange-energy cumulants are calculated
by expanding powers of the exchange Hamiltonian
into products of particle exchanges and
evaluating the corresponding permutation
expectation values.
For the native thermal probe, the internal
states are obtained from the one-particle
reduced density matrices of the conditional
trimer Gibbs state.

The minimum internal dimensions and measurement
contrasts are determined by enumerating signed
integer partitions at each internal dimension
and identifying families with identical
lower-order cycle traces but distinct traces
at the prescribed detection order.

\bibliographystyle{apsrev4-2}
\bibliography{references}